\documentclass[11pt]{article}
\usepackage{times}
\usepackage{amssymb}
\usepackage{amsmath}
\usepackage{xspace,multirow}
\usepackage[shortlabels,inline]{enumitem}
\usepackage{calc}
\usepackage{amsthm}
\usepackage{comment}
\usepackage{etoolbox}

\usepackage{algorithm}
\usepackage{algpseudocodex}
\usepackage{caption}
\usepackage{url}
\newlist{flenumerate}{enumerate}{2}
\setlist[flenumerate,1]{label=(\alph*), leftmargin=*, topsep=0.3ex, font=\upshape}
\newlist{flitemize}{itemize}{2}
\setlist[flitemize,1]{label=$\bullet$, leftmargin=*, topsep=0.1ex}

\makeatletter
\pretocmd{\algpx@startCodeCommand}{%
  \ifbool{algpx@firstLine}{}{\vspace{2pt}}%
}{}{}
\makeatother

\algrenewcommand\algorithmicrequire{\textbf{Input:}}
\algrenewcommand\algorithmicensure{\textbf{Output:}}
\makeatletter
\algnewcommand{\LineComment}[1]{\Statex \hskip\ALG@thistlm \(\triangleright\) #1}
\algnewcommand{\LeftComment}[1]{%
  \begingroup
  \setbool{algpx@rightComments}{false}%
  \Comment{#1}%
  \endgroup
}

\newcommand{\clonelabel}[2]{\@bsphack
  \expandafter\ifx\csname r@#2\endcsname\relax
  \else\protected@write\@auxout{}{\string\newlabel{#1}%
    {\csname r@#2\endcsname}}%
  \fi
  \expandafter\ifx\csname r@#2@cref\endcsname\relax
  \else\protected@write\@auxout{}{\string\newlabel{#1@cref}%
    {\csname r@#2@cref\endcsname}}%
  \fi
  \@esphack}

\newlength\xvec@height%
\newlength\xvec@depth%
\newlength\xvec@width%
\newcommand{\xvec}[2][]{%
  \ifmmode%
    \settoheight{\xvec@height}{$#2$}%
    \settodepth{\xvec@depth}{$#2$}%
    \settowidth{\xvec@width}{$#2$}%
  \else%
    \settoheight{\xvec@height}{#2}%
    \settodepth{\xvec@depth}{#2}%
    \settowidth{\xvec@width}{#2}%
  \fi%
  \def\xvec@arg{#1}%
  \def\xvec@dd{:}%
  \def\xvec@d{.}%
  \raisebox{.2ex}{\raisebox{\xvec@height}{\rlap{%
    \kern.05em
    \begin{tikzpicture}[scale=1]
    \pgfsetroundcap
    \draw (.05em,0em)--(\xvec@width-.05em,0em);
    \draw (\xvec@width-.05em,0em)--(\xvec@width-.25em,.15em);
    \draw (\xvec@width-.05em,0em)--(\xvec@width-.25em,-.15em);
    \ifx\xvec@arg\xvec@d%
      \fill(\xvec@width*.45,.5ex) circle (.5pt);%
    \else\ifx\xvec@arg\xvec@dd%
      \fill(\xvec@width*.30,.5ex) circle (.5pt);%
      \fill(\xvec@width*.65,.5ex) circle (.5pt);%
    \fi\fi%
    \end{tikzpicture}%
  }}}%
  #2%
}
\makeatother

\renewcommand{\vec}[1]{\xvec[]{#1}}

\usepackage[colorlinks=true,urlcolor=blue, citecolor=red,linkcolor=blue,linktocpage,pdfpagelabels, bookmarksnumbered,bookmarksopen]{hyperref}
\usepackage[hyperpageref]{backref}
\usepackage{color}

\newenvironment{proofof}[1]{\begin{proof}[Proof of {#1}]}{\end{proof}}

\newtheorem{theorem}{Theorem}[section]
\newtheorem{lemma}[theorem]{Lemma}
\newtheorem{corollary}[theorem]{Corollary}
\newtheorem{claim}[theorem]{Claim}

\theoremstyle{definition}
\newtheorem{remark}[theorem]{Remark}

\newcommand{\np}{{\em NP}\xspace}
 
\newcommand{\npcomplete}{\np-complete\xspace}

\DeclareMathOperator{\supp}{supp}

\newcommand{\R}{\ensuremath{\mathbb R}}
\newcommand{\Z}{\ensuremath{\mathbb Z}}

\newcommand{\C}{\ensuremath{\mathcal{C}}}

\newcommand{\I}{\ensuremath{\mathcal I}}
\newcommand{\F}{\ensuremath{\mathcal F}}
\newcommand{\D}{\ensuremath{\mathcal D}}

\newcommand{\Pc}{\ensuremath{\mathcal P}}

\newcommand{\es}{\ensuremath{\emptyset}}
\newcommand{\assign}{\ensuremath{\leftarrow}}

\newcommand{\ceil}[2][]{\ensuremath{\bigl\lceil{#2}\bigr\rceil}_{{#1}}}
\newcommand{\floor}[2][]{\ensuremath{\bigl\lfloor{#2}\bigr\rfloor}_{{#1}}}

\newcommand{\gm}{\ensuremath{\gamma}}
\newcommand{\Gm}{\ensuremath{\Gamma}}

\newcommand{\sse}{\subseteq}

\newcommand{\tc}{\ensuremath{\widetilde c}}
\newcommand{\tf}{\ensuremath{\widetilde f}}

\newcommand{\hd}{\ensuremath{\widehat d}}
\newcommand{\hti}{\ensuremath{\widehat i}}

\newcommand{\hf}{\ensuremath{\widehat f}}

\newcommand{\hy}{\ensuremath{\widehat y}}

\newcommand{\bx}{\ensuremath{\overline x}}
\newcommand{\by}{\ensuremath{\overline y}}

\newcommand{\bz}{\ensuremath{\overline z}}

\newcommand{\ld}{\ensuremath{\lambda}}
\newcommand{\Ld}{\ensuremath{\Lambda}}
\newcommand{\kp}{\ensuremath{\kappa}}
\newcommand{\al}{\ensuremath{\alpha}}
\newcommand{\tht}{\ensuremath{\theta}}

\newcommand{\dt}{\ensuremath{\delta}}
\newcommand{\Dt}{\ensuremath{\Delta}}
\newcommand{\sg}{\ensuremath{\sigma}}

\newcommand{\ve}{\ensuremath{\varepsilon}}

\newcommand{\into}{\ensuremath{\mathrm{in}}}
\newcommand{\out}{\ensuremath{\mathrm{out}}}

\newcommand{\alg}{\ensuremath{\mathsf{Alg}}\xspace}

\newcommand{\ssufp}{\ensuremath{\mathsf{SSUFP}}\xspace}
\newcommand{\sink}{terminal\xspace}
\newcommand{\sinks}{\sink{}s\xspace}
\newcommand{\lgdemd}[1][{0.5}]{\ensuremath{{#1}}-large-demand\xspace}
\newcommand{\bidir}[1]{\ensuremath{\overleftrightarrow{{#1}}}}
\newcommand{\spT}{\Gm}
\newcommand{\gbi}{\bidir{G}}
\newcommand{\ebi}{\bidir{E}}
\newcommand{\tpartition}{$3$-\textsc{Partition}\xspace}

\newcommand{\dgg}{\ensuremath{\mathsf{DGG}}\xspace}

\newcommand{\dmax}[1][]{\ensuremath{d_{\max}^{{#1}}}}
\newcommand{\pth}[1][]{\ensuremath{P^{{#1}}}}
\newcommand{\Pf}{\pth[f]}
\newcommand{\Ph}{\pth[h]}
\newcommand{\Ppr}{\pth[]}
\newcommand{\Ptf}{\pth[]}
\newcommand{\vPtf}{\vec{\Ptf}}

\newcommand{\ts}{R}
\newcommand{\tset}{M}
\newcommand{\thresh}{\tau}
\newcommand{\exc}{\xi}

\newcommand{\ext}{\Ld}

\newcounter{capbullet}
\newcounter{costbullet}

\usepackage{xcolor}  
\usepackage[colorinlistoftodos,prependcaption,textsize=footnotesize]{todonotes}

\makeatletter
\def\@citex[#1]#2{\leavevmode
  \let\@citea\@empty
  \@cite{\@for\@citeb:=#2\do
    {\@citea\def\@citea{,\penalty\@m\ }%
\edef\magic##1{\let##1\expandafter\noexpand\csname bibalias@\@citeb\endcsname}%
\magic\tmp \ifx\tmp\relax\else \let\@citeb\tmp\fi
     \edef\@citeb{\expandafter\@firstofone\@citeb\@empty}%
     \if@filesw\immediate\write\@auxout{\string\citation{\@citeb}}\fi
     \@ifundefined{b@\@citeb}{\hbox{\reset@font\bfseries ?}%
       \G@refundefinedtrue
       \@latex@warning
         {Citation `\@citeb' on page \thepage \space undefined}}%
       {\@cite@ofmt{\csname b@\@citeb\endcsname}}}}{#1}}
\def\bibalias#1#2{\expandafter\def\csname bibalias@#1\endcsname{#2}}
\makeatother

\title{Single-Source Minimum-Cost Unsplittable Flow in General Directed Graphs}
\author{
    Nikhil Kumar\thanks{{\tt kumar.nikhil@tifr.res.in}.
    Tata Institute of Fundamental Research, Mumbai 400005, INDIA.} 
\and 
    Chaitanya Swamy\thanks{{\tt cswamy@uwaterloo.ca}.
    Dept. of Combinatorics and Optimization, Univ. Waterloo, Waterloo, ON N2L 3G1, CANADA.}
}

\date{} 

\begin{document}

\bibalias{DinitzGG99}{dinitzSingleSourceUnsplittableFlow1999}
\bibalias{MorellS22}{morellSingleSourceUnsplittable2022}
\bibalias{Skutella02}{skutellaApproximatingSingleSource2002}
\bibalias{LinharesS18}{linharesApproximatingMincostChainconstrained2018}
\bibalias{TraubVZ24}{traubSingleSourceUnsplittableFlows2024}
\bibalias{BansalRS22}{bansal2022flow}
\bibalias{MajthoubSW25}{majthoub2025integer}
\bibalias{Kleinberg96a}{kleinbergApproximationAlgorithmsDisjoint1996}
\bibalias{Kleinberg96b}{kleinbergSingleSourceUnsplittableFlow1996}
\bibalias{Kolliopoulos07}{kolliopoulos2007edge}
\bibalias{AhujaMO93}{ahujaNetworkFlowsTheory1993}
\bibalias{Williamson19}{williamsonNetworkFlowAlgorithms2019}
\bibalias{GrandoniMW22}{grandoni2022ptas}

\maketitle

\begin{abstract}
We consider the min-cost {\em single-source unsplittable flow problem} (\ssufp). We are
given a digraph $D=(V,A)$ with arc costs, source node $s$, \sink-set $T\sse V-\{s\}$
with demands $\{d_t\}_{t\in T}$, and a splittable flow $\by$. The goal is to
find an unsplittable flow, wherein the demand of each \sink $t$ is routed along a single
$s\leadsto t$ path, where the flow (or congestion) on each arc $a$ is close to $\by_a$. 

We consider general \ssufp instances, i.e., arbitrary digraphs and arbitrary
demands, and obtain three main results. Let $d_{\max}=\max_{t\in T}d_t$ and $k=|T|$.
First, 
we show that one can obtain an
unsplittable flow of cost $O(1)\cdot c^T\by$ incurring $O(d_{\max})$ edge-congestion
error. This is the first result showing that a relaxation of the Goemans' conjecture
holds, wherein we obtain approximate cost-preservation and $O(d_{\max})$ edge-congestion
error. The cost-approximation factor can be made $1+\ve$ 
incurring $O\bigl(\log\frac{1}{\ve}\bigr)\cdot d_{\max}$ edge-congestion error.
Second, we show that if we relax unsplittability to $2$-splittability, then we can in
fact achieve {\em cost-preservation and two-sided $d_{\max}$ edge-congestion error}, i.e.,
obtain a $2$-splittable flow of cost at most $c^T\by$ where the flow on each arc $a$ lies in
$[\by_a-d_{\max},\by_a+d_{\max}]$. This result is tight in the sense that it is known
that such a result is not possible for unsplittable flows, even if one ignores costs, or
only requires upper bounds of $\by_a+d_{\max}$ on each arc $a$. 
Third, we show that one can obtain a {\em cost-preserving unsplittable flow} incurring
two-sided $O(\log k)\cdot d_{\max}$ edge-congestion error.

We also show a reduction from \ssufp to undirected \ssufp showing that if one
has an algorithm for \ssufp on undirected graphs that returns a cost-preserving
unsplittable flow with bounded edge-congestion error, then we can also obtain such an 
algorithm for \ssufp. 
\end{abstract}

\section{Introduction}
Network flow problems constitute a broad and extensively-studied class of 
combinatorial-optimization problems; see, e.g., the classical text~\cite{AhujaMO93} or the
more recent textbook~\cite{Williamson19}.
One widely-studied network-flow problem 
is the {\em single-source unsplittable flow problem} (\ssufp), introduced by
Kleinberg~\cite{Kleinberg96a,Kleinberg96b}, wherein we are   
given a directed graph $D=(V,A)$, a source $s\in V$, and a
set $T\sse V-\{s\}$ of {\em \sinks} 
with corresponding nonnegative demands $\{d_t\}_{t\in T}$. 
Typically, we have some nonnegative arc capacities $\{u_a\}_{a\in A}$, and
we seek an $s\leadsto t$ path $P_t$ for all $t\in T$ such that routing $d_t$ units of flow
on $P_t$ for all $t\in T$ respects the capacities. Such a flow, where the entire flow to
each \sink $t\in T$ is 
routed along a single $s$-$t$ path, is called an {\em unsplittable flow}. A splittable (or
``normal'') flow is one where the flow of commodity $i$ can be split along multiple
paths. 
We use arcs and edges interchangeably.
Throughout, we use $a$ (or sometimes $e$) to index the arcs in $A$. Unless otherwise
qualified, when we just say flow, we mean splittable flow. 

For $v\in V$, let $\Pc_v$ denote the collection of all $s\leadsto v$ paths in $D$.
Let $\Pc=\bigcup_{t\in T}\Pc_t$. 
Given a splittable flow $(\by_P)_{P\in\Pc}$, we can associate with it the 
{\em edge-congestion vector} $\by\in\R_+^A$, where $\by_a=\sum_{P\in\Pc:a\in P}\by_P$ is the
total amount of flow routed on paths containing arc $a$. As is standard in network-flow
theory, we can readily move between the path-specification of a splittable flow and its
representation in terms of the edge-congestion vector.
We therefore overload notation and use $\by$ to denote both the path-specification of the 
flow and its edge-congestion vector; the usage will be clear from the context. 

In {\em min-cost \ssufp}, we are also given some nonnegative arc costs 
$\{c_a\}_{a\in A}$. The cost of a flow $(\by_P)_{P\in\Pc}$ 
with associated edge-congestion vector $\by\in\R_+^A$ is 
$\sum_{P\in\Pc}c(P)\by_P=\sum_{a\in A}c_a\by_a$. 
The goal in min-cost \ssufp 
is to find a minimum-cost unsplittable
flow. 
However, even deciding if there exists an unsplittable flow is \npcomplete, so to obtain
such a flow efficiently, we relax this goal and allow some additive  
violation of the edge capacities. Note that one needs to allow at least $d_{\max}$
additive violation of edge capacities, since there are simple examples where any
unsplittable flow must incur this much violation.%
\footnote{For instance, suppose there is one \sink $t$ and $d_t$ parallel $(s,t)$
arcs with capacity $1$; there is a splittable flow respecting these edge capacities, but
any unsplittable flow must violate the capacity of some arc by $d_t-1$.}
Since a minimum-cost {\em splittable} flow can be found efficiently, one way of
approaching this algorithmic problem (both with and without edge costs), 
and the focus of essentially the entirety of work in this area,%
\footnote{We are considering here the setting where we need to route {\em all} \sinks
unsplittably. There is an orthogonal line of work that seeks to find a maximum-weight set
of \sinks that can be routed unsplittably without any violation of edge capacities;
we discuss this briefly in Section~\ref{relwork}.}
is by devising a ``rounding'' algorithm for converting a splittable flow into an
unsplittable flow while incurring only a ``limited'' increase in cost, and a ``limited'' 
additive increase in the edge congestion.

\subsection{Our contributions}
Our first contribution is to establish the {\em first} such result for {\em general}
min-cost \ssufp instances (i.e., arbitrary digraphs and arbitrary demands). 
Let $k=|T|$, and let $d_{\max}:=\max_{t\in T}d_t$. 
We prove the following. 

\begin{theorem}[Proved in Section~\ref{dir}]
\label{infmainres} \label{introthm} \label{maindir}
Given a splittable flow 
$\by\in\R_+^A$ and nonnegative arc costs $\{c_a\}_{a\in A}$, we can obtain in
polynomial time an unsplittable flow of cost at most $3\cdot c^T\by$,
whose edge-congestion vector $\tf$ satisfies
$\tf_a\leq \by_a+4\cdot d_{\max}$ for all $a\in A$. 
\end{theorem}

We have not aimed to obtain the tightest constants above in the cost bound, or in
the $O(d_{\max})$ edge-congestion bound. 
Our goal is to convey the {\em qualitative} message that for {\em arbitrary} directed
graphs and demands, one can convert any splittable flow into an unsplittable flow incurring  
only a constant-factor blow up in the cost and an additive $O(d_{\max})$ increase in edge
congestion.  
We note that, as we discuss later, one can tradeoff the cost-approximation and the
edge-congestion error, even obtaining cost-approximation arbitrarily close to $1$ with a
corresponding blow-up in the edge-congestion error.

The literature on (min-cost) unsplittable flows contains various conjectures on how well
one can round a splittable flow into an unsplittable one. Following the influential work
of Dinitz, Garg, and Goemans~\cite{DinitzGG99}, which showed how to convert a splittable
flow into an unsplittable one incurring only an additive $d_{\max}$ increase in edge
congestion, Goemans conjectured that, for min-cost \ssufp, one can do so without
increasing the cost. This conjecture gained much attention over the years, and was the
most-prominent conjecture on min-cost \ssufp. More-recently,
Morell and Skutella~\cite{MorellS22} postulated two conjectures in the setting where 
$D$ is a directed acyclic graph (DAG): (a) for the
setting without costs, one can round a splittable flow while
incurring two-sided error of $\pm d_{\max}$ in the edge congestion (generalizing the
result of~\cite{DinitzGG99}); and (b) for the cost-setting, in a similar vein as
Goemans' conjecture, one can achieve the rounding in (a) without increasing the cost. 
We refer to conjecture (a) as the unweighted MS-conjecture; and
refer to conjecture (b), which is a common strengthening of Goemans'
conjecture and conjecture (a), as the MS-conjecture for min-cost \ssufp. 
The assumption that $D$ is a DAG is there because we require edge-congestion lower
bounds (of $\by_a-d_{\max}$ for arc $a$), as the presence of cycles changes the nature of
the problem considerably (see~\cite{TraubVZ24}).%
\footnote{Alternatively, one could assume that the input splittable flow $\by$ is acyclic,
i.e., its support has no directed cycles, and restrict oneself to use edges in the
support.}  

{\em All these conjectures have now been disproved}~\cite{Rybin26,BercziLRT26}.
In light of this, Theorem~\ref{maindir} shows that a relaxation of
Goemans' conjecture on min-cost \ssufp holds, where we obtain approximate cost
preservation with $O(d_{\max})$ additive increase in edge-congestion. 
Furthermore, as we discuss below, 
enroute to Theorem~\ref{maindir}, we prove that a certain tight relaxation of the 
{\em strongest} of the above conjectures, namely the MS-conjecture for min-cost \ssufp,
holds. 
We obtain Theorem~\ref{maindir}, by first constructing a relaxation of an unsplittable
flow, namely a {\em $2$-splittable flow}, wherein the demand of each \sink is routed on at
most $2$ paths. 

Our second contribution is to show that 
{\em the MS conjecture for min-cost \ssufp holds under this relaxation of unsplittable flows.} 
That is, we can convert a splittable flow into a $2$-splittable flow of no greater cost
and incurring $\pm d_{\max}$ additive error in the edge congestion.

\begin{theorem}[see Theorem~\ref{hyrefinethm} (a)] 
\label{intro-twosplit}
Given a splittable flow $\by\in\R_+^A$ in a DAG $D=(v,A)$ and nonnegative arc
costs $\{c_a\}_{a\in A}$, we can obtain in
polynomial time a $2$-splittable flow of cost at most $c^T\by$, whose congestion vector
$\hy$ satisfies $|\hy_a-\by_a|\leq d_{\max}$ for all $a\in A$. 
\end{theorem}

Given that Goemans' conjecture and the MS-conjecture for min-cost \ssufp are now known to
be false, the relaxation to $2$-splittable flows is, in a sense, the tightest
relaxation of unsplittable flows that one can hope for, in terms of path-decomposition of 
the flow, if we seek cost-preservation, and edge-congestion error within $\pm d_{\max}$. 
Moreover, to our knowledge, this is the first result that obtains purely additive
$O(d_{\max})$ (two-sided) edge-congestion error, even for the relaxation to $k$-splittable
flows. 


We obtain Theorem~\ref{maindir} via a refinement of Theorem~\ref{intro-twosplit} that
applies to instances where $d_t\geq 0.5d_{\max}$ for all $t\in T$. (This can
be enforced incurring a factor-$2$ loss in the additive edge-capacity violation; see
Theorem~\ref{rednthm}.) 
We show that for such instances, the statement of Theorem~\ref{intro-twosplit} can be
strengthened so that we also have 
$d_{\max}\cdot c\bigl(\supp(\hy)\bigr)=O(c^T\by)$. 
Using the algorithm of~\cite{DinitzGG99} to convert $\hy$ to an unsplittable flow then
yields Theorem~\ref{maindir}.

\medskip
Our third contribution is to show that the MS-conjecture for min-cost \ssufp holds 
with $\pm O(\log k)d_{\max}$ edge-congestion error (Section~\ref{logksec}).
We show how to efficiently obtain an unsplittable
flow with {\em two-sided} $O(\log k)\cdot d_{\max}$ edge-congestion error
(Theorem~\ref{logkthm}). Utilizing a reduction of Swamy et al.~\cite{SwamyTVZ26} (or a
reduction of Linhares and Swamy~\cite{LinharesS18}), this then
implies that one can obtain a {\em cost-preserving} unsplittable flow with 
$\pm O(\log k)\cdot d_{\max}$ edge-congestion error (Theorem~\ref{costlogk}). To our
knowledge, 
the {\em only} prior result yielding two-sided edge-congestion error and/or cost
preservation that applies to {\em general} \ssufp instances (i.e., arbitrary directed
graphs and arbitrary demands) is a very recent result of~\cite{CherniavskiiKMS26}, who
obtain a significantly-larger edge-congestion error of $\pm O(\sqrt{k})\cdot d_{\max}$. 
(We have recently learned that, concurrently and independently, Garg et
al.~\cite{GargLRRS26} have also obtained $\pm O(\log k)\cdot d_{\max}$ edge-congestion
error.)
Two-sided edge-congestion error can be viewed as a discrepancy-style guarantee, and we note
that there are various settings related to, but combinatorially quite distinct from,
unsplittable flows in a directed graph, where such discrepancy results are known; see,
e.g., \cite{BercziLRT26,LiuR26} and the references therein; some of these settings can be
cast as special cases of unsplittable flow.

In Section~\ref{tradeoffsec}, we present various tradeoff results. 
We obtain a generalization of  
Theorem~\ref{maindir} showing that one can trade off the cost-approximation and
edge-congestion error (Theorem~\ref{tradeoff}), and 
a generalization of Theorem~\ref{logkthm} showing that one can trade off the
``unsplittability of the flow'' and the two-sided edge-congestion error
(Theorem~\ref{numpaths}). Furthermore, by combining Theorem~\ref{tradeoff} and the
algorithm underlying Theorem~\ref{logkthm}, we show that one can obtain cost-approximation
factor $(1+\ve)$ and edge-congestion error $O\bigl(\log\frac{1}{\ve}\bigr)\cdot d_{\max}$
(Theorem~\ref{costfptas}). 
Thus, one can obtain an almost cost-preserving unsplittable flow by suitably
increasing the edge-congestion error.

\medskip
While the primary focus of this paper is on directed graphs, we briefly consider
undirected graphs in Section~\ref{undir}. Our main result here is a {\em reduction}
showing that {\em obtaining a cost-preserving unsplittable flow in undirected graphs is
no easier than obtaining a cost-preserving unsplittable flow in directed graphs}
(Theorem~\ref{undirrednthm} and Corollary~\ref{undirredncor}).  
Given the recent refutation of Goemans' conjecture, this shows that even on undirected
graphs, one cannot always obtain a cost-preserving unsplittable flow incurring only
$d_{\max}$ edge-congestion error.

\subsection{Other related work} \label{relwork}
Single-source unsplittable flows were introduced by
Kleinberg~\cite{Kleinberg96a,Kleinberg96b}. Besides the version of the problem we study,
wherein we seek to route the demands of all \sinks unsplittably incurring small
edge-congestion error, Kleinberg also introduced two other unsplittable-flow variants: 
(1) route the maximum number of \sinks (or a maximum-weight set of \sinks) unsplittably
without any violation of edge capacities; and (2) partition the \sinks into the fewest
number of sets (rounds) such that each \sink-set can be routed unsplittably without
violating edge capacities. These other versions have also been studied, and problem
(1) in particular has received a great deal of attention; we refer the reader to the
survey~\cite{Kolliopoulos07} and the paper~\cite{GrandoniMW22} for more information on
these variants.

For the problem we study, $O(d_{\max})$ edge-congestion error, even in the two-sided
sense, was known to be achievable in certain special cases of \ssufp. 
Traub et al.~\cite{TraubVZ24}
showed that in planar graphs, one can achieve $\pm d_{\max}$ edge-congestion error (i.e.,
the unweighted MS-conjecture holds), and one obtain a cost-preserving unsplittable flow
with $\pm 2d_{\max}$ edge-congestion error. Subsequently~\cite{SwamyTVZ26} showed that the
latter can be derived from the former in a black-box fashion. Morell and
Skutella~\cite{MorellS22} showed that the MS-conjecture for min-cost \ssufp holds if
demands are such that $d_t$ divides $d_{t'}$ whenever $d_t\leq d_{t'}$ (see
Theorem~\ref{skutellathm}). 

Baier et al.~\cite{BaierKS05} introduced the notion of $k$-splittable flows.
$k$-splittable flows~\cite{Kolliopoulos05,SalazarS09} obtain edge-congestion upper bounds
incurring {\em both} a multiplicative violation of edge capacities and $O(d_{\max})$
additive violation, i.e., obtain bounds stating that the flow on each arc $a$ in the
$k$-splittable flow is at most
$\gm\cdot\by_a+\beta\cdot d_{\max}$, where $\by$ is the input splittable flow. The
closest point of comparison to our result on $2$-splittable flows
(Theorem~\ref{intro-twosplit}) is the work~\cite{Kolliopoulos05}, which shows that one can
achieve $\gm=\frac{4}{3}, \beta=\frac{2}{3}$.

Some recent work has studied unsplittable multicommodity flows. 
In particular, Majthoub et al.~\cite{MajthoubSW25} showed that the unweighted-MS
conjecture holds for series-parallel digraphs
We refer the reader to the thesis~\cite{Aleman26} for further information on this class of
problems.

\section{Preliminaries} \label{prelim}
For an integer $n\geq 0$, we use $[n]$ to denote $\{1,2,\ldots,n\}$.
For any set $S$, vector $x\in\R^S$, and subset $A\sse S$, we use $x(A)$ to denote
$\sum_{e\in A}x_e$.
For $\al\in\R$ and $\kp\in\R_+$, we use the shorthand notation 
$\floor[\kp]{\al}:=\kp\cdot\floor{\frac{\al}{\kp}}$ to denote the
largest multiple of $\kp$ that is at most $\al$, and 
$\ceil[\kp]{\al}:=\kp\cdot\ceil{\frac{\al}{\kp}}$ to denote the
smallest multiple of $\kp$ that is at least $\al$. 

We use $\bigl(D=(V,A),\{c_a\}_{a\in A},s\in V,T\sse V,\{d_t\}_{t\in T}\bigr)$ to denote a
min-cost \ssufp instance. Note that we do not include capacities in the specification of
an instance as these will be determined by an input splittable flow.
By discarding zero demands and scaling, we may assume that $d_t\geq 1$ for all $t\in T$. 
{\em Unless otherwise stated, we will always assume that $D$ is a DAG
and that the $c_a$'s are nonnegative.} 
When considering lower bounds on the arc-flow values (e.g., when we seek two-sided
edge-congestion bounds) we explicitly need $D$ to be acyclic. If we are only interested in 
arc-flow upper bounds (as in Theorem~\ref{maindir}), given that the arc-costs are
nonnegative it is without loss of generality to assume that $D$ is acyclic. This is
because given an input splittable flow, we can first move to an {\em acyclic} flow---i.e.,
the support of the flow has no directed cycles---by canceling flow along directed
cycles, and then take $D$ to be the support of this acyclic flow.

Throughout, $k=|T|$ denotes the number of \sinks, and 
$d_{\max}:=\max_{t\in T}d_t$ denotes the maximum \sink demand. 
Let $\Pc_t$ be the collection of all $s\leadsto t$ paths in $D$, and
$\Pc=\bigcup_{t\in T}\Pc_t$. 


For a splittable flow, one can easily move between
its path-representation, where we specify $s\leadsto t$ flow-carrying paths, and its arc
representation where we specify the edge-congestion vector.
The path-specification $(x_P)_{P\in\Pc}$ of a splittable flow induces the edge-congestion
vector $x\in\R_+^A$ given by $x_a=\sum_{P\in\Pc:a\in P}x_P$ for all $a\in A$.
This vector $x$ satisfies the {\em conservation conditions} that the net-inflow
$x\bigl(\dt^\into(v)\bigr)-x\bigl(\dt^{\out}(v)\bigr)$ to a node $v$ is $0$, if
$v\notin\{s\}\cup T$, is $d_t$ if $v=t$, and is $-\sum_{t\in T}d_t$ if 
$v=s$.
Conversely, given an arc-flow vector $z\in\R_+^A$ satisfying the conservation conditions,
one can move to a path-specification of a splittable flow in $D$ with edge-congestion
vector at most $z$ by considering the path-cycle decomposition of $z$. 
(Note that since $D$ is a DAG, there are no cycles in this decomposition.)



We emphasize however that 
{\em for an unsplittable flow, we will always require a specification involving
source-\sink paths}. This is because determining if an edge-congestion vector conforms to
the path-specification of an unsplittable flow is an 
\npcomplete problem; one can reduce, for instance, \tpartition to this problem (see
Appendix~\ref{append-hardness}).  
We will not belabor this point, and, throughout, when we refer to an unsplittable flow 
in terms of an edge-congestion vector, 
we will always have a corresponding path-specification at hand. 

\medskip
We utilize three prior results on unsplittable flows, encapsulated in
Theorems~\ref{dggthm}--\ref{costredn} below. 

\begin{theorem}[\cite{DinitzGG99}] \label{dggthm}
There is an efficient algorithm, referred to as the \dgg algorithm from now on, that given
an \ssufp instance $\bigl(D=(V,A),s\in V,T\sse V,\{d_t\}_{t\in T}\bigr)$ and a splittable
flow $\by\in\R_+^A$, returns an unsplittable flow $\tf$ satisfying
$\tf_a\leq\by_a+d_{\max}$ for all $a\in A$, where $d_{\max}=\max_{t\in T}d_t$.
\end{theorem}

\begin{theorem}[Theorem 4 in~\cite{MorellS22}] \label{skutellathm}
Let $\bigl(D=(V,A),\{c_a\}_{a\in A},s\in V,T\sse V,\{d_t\}_{t\in T}\bigr)$ be a min-cost
\ssufp instance where 
for any two \sinks $t,t'\in T$, we have that $d_t$ divides $d_{t'}$ or vice versa. 
Given a splittable flow $\by\in\R_+^A$ for the instance, one can
efficiently find an unsplittable flow $\tf$ such that 
(a) $c^T\tf\leq c^T\by$, and 
(b) $|\tf_a-\by_a|\leq d_{\max}$ for all $a\in A$, where
$d_{\max}=\max_{t\in T}d_t$. 
\end{theorem}

\begin{theorem}[Reduction from min-cost \ssufp to \ssufp; Theorem 2.2 in~\cite{SwamyTVZ26}
    paraphrased] \label{costredn}
Suppose we are interested in flows satisfying some property (*), e.g., being
unsplittable, or being $2$-splittable. 
Suppose that we have an algorithm $\alg$ that given a \ssufp instance, and a splittable
flow $\by$ returns a flow $z$ such that: (i) $z_a=0$ whenever $y_a=0$; (ii) $z$ satisfies
property (*); and (iii) $|z_a-y_a|\leq\Dt$ for all $a\in A$. 
Then, given arc costs $\{c_a\}_{a\in A}$, 
one can utilize $\alg$ to convert a splittable flow $\by$ into a flow $z$ satisfying
property (*) such that $c^Tz\leq c^Ty$ and $|z_a-\by_a|\leq 2\Dt$ for all $a\in A$. This
holds for {\em arbitrary} arc-costs, i.e., even in the presence of negative arc costs.
\end{theorem}

\subsection{Reduction to the large-demand setting} \label{redn} 
Say that an instance is a {\em \lgdemd[\tht] instance} if $d_t\geq\tht\cdot d_{\max}$
for all $t\in T$. 
It will often be convenient to consider \lgdemd[{\tht}] instances, for some $\tht\in(0,1)$;
utilizing an idea from~\cite{Skutella02}, one can show that an algorithm that works 
for \lgdemd[{\tht}] instances 
can be converted to one that works for {\em all} instances by increasing the
edge-congestion error by at most a $\frac{1}{1-\tht}$-factor, 
implying that such a large-demand assumption can be made without much loss.
We now describe this reduction.

We say that an algorithm is an {\em $(\al,\beta)$-approximation algorithm} for a class $\C$
of min-cost \ssufp instances, or achieves an $(\al,\beta)$-approximation for class $\C$,
if for any instance in $\C$ and any splittable flow $\by$ for that instance, 
it returns an unsplittable flow of cost at most $\al\cdot c^T\bx$, 
where (*) the flow on any edge $e$ is at most $\by_a+\beta\cdot d_{\max}$; we say that it
is a {\em two-sided} $(\al,\beta)$-approximation algorithm for $\C$ (or achieves a
two-sided $(\al,\beta)$-approximation for $\C$) if a stronger version
of (*) holds: the flow on any arc $a$ lies in 
$[\by_a-\beta\cdot\dmax, \by_a+\beta\cdot\dmax]$.
When $\C$ is the set of all instances, we simply say $(\al,\beta)$-approximation
algorithm, and two-sided $(\al,\beta)$-approximation algorithm.

\begin{theorem} \label{rednthm} 
Given an $(\al,\beta)$-approximation algorithm $\alg$ for \lgdemd[{\tht}] instances, one can
obtain an $\bigl(\al,\frac{\beta}{1-\tht}\bigr)$-approximation algorithm using 
$O(\log d_{\max})$ calls to $\alg$. Moreover, if $\alg$ is a two-sided
$(\al,\beta)$-approximation algorithm for \lgdemd[{\tht}] instances, then the resulting
algorithm is a two-sided $\bigl(\al,\frac{\beta}{1-\tht}\bigr)$-approximation algorithm.
\end{theorem} 

\begin{proof}
Let $\I=\bigl(D=(V,A),\{c_a\}_{a\in A},s\in V,T\sse V,\{d_t\}_{t\in T}\bigr)$ be a (general)
min-cost \ssufp instance, 
and $\by$ be a splittable flow in $D$. 
Recall that the minimum demand is at least $1$. 
Let $r=\floor{\log_{1/\tht}\dmax}$. For $j=0,1,\ldots r$, let 
$\I_j$ denote the instance with \sink-set 
$T_j:=\bigl\{t\in T:\tht^{j+1}\cdot\dmax<d_t\leq\tht^j\cdot\dmax\bigr\}$, and let 
$\dmax[{j}]=\max_{t\in T_j}d_t$, which is at most $\tht^j\cdot\dmax$.
We can write $\by=\by^{(0)}+\by^{(1)}+\ldots+\by^{(r)}$, where $\by^{(j)}$ is a splittable
flow for the \sinks in $T_j$. (For instance, one can consider the path-decomposition of
$\by$, and take $\by^{(j)}$ to be the flow obtained by considering the flow paths for
\sinks in $T_j$.)
Clearly, each $\I_j$ instance is a \lgdemd[{\tht}] instance. 

We obtain an unsplittable flow $\tf^{(j)}$ for each $\I_j$ using \alg, and
simply combine these unsplittable flows, i.e., return
$\tf:=\tf^{(0)}+\tf^{(1)}+\ldots+\tf^{(r)}$. We have
\begin{alignat}{1}
c^T\tf=\sum_{j=0}^rc^T\tf^{(j)} & \leq\sum_{j=0}^r\al\cdot c^T\by^{(r)}=\al\cdot c^T\by 
\label{costineq} \\ 
\text{and} \qquad
\tf_a=\sum_{j=0}^r\tf^{(j)}_a & \leq
\sum_{j=0}^r\bigl(\by^{(r)}_a+\beta\cdot\dmax[{j}]\bigr)
\leq\by_a+\sum_{j=0}^r\beta\cdot\tht^j\cdot\dmax
\leq\by_a+\frac{\beta}{1-\tht}\cdot\dmax.
\label{flowineq}
\end{alignat}
The inequality in \eqref{costineq} and the first inequality in \eqref{flowineq} follow
because $\alg$ is an $(\al,\beta)$-approximation algorithm for \lgdemd[{\tht}]
instances. Thus, we 
obtain an $\bigl(\al,\frac{\beta}{1-\tht}\bigr)$-approximation for $\I$.

If $\alg$ is a two-sided $(\al,\beta)$-approximation algorithm for \lgdemd[{\tht}] instances, then
we also have
\begin{equation*}
\tf_a \geq \sum_{j=0}^r\bigl(\by^{(r)}_a-\beta\cdot\dmax[{j}]\bigr)
\geq\by_a-\sum_{j=0}^r\beta\cdot\tht^j\cdot\dmax
\geq\by_a-\frac{\beta}{1-\tht}\cdot\dmax
\end{equation*}
which shows the resulting algorithm is a two-sided
$\bigl(\al,\frac{\beta}{1-\tht}\bigr)$-approximation algorithm.  
\end{proof}

\section{\boldmath Constant-factor cost approximation with $O(d_{\max})$ edge-congestion
  error} \label{dir} 
Recall that the input is an directed min-cost \ssufp instance 
$\bigl(D=(V,A),\{c_a\}_{a\in A},s\in V,T\sse V,\{d_t\}_{t\in T}\bigr)$. (So $D$ is a DAG
and the $c_a$'s are nonnegative.) 
We are also given a splittable flow $\by\in\R_+^A$. 
Let $C:=\sum_{a\in A}c_a\by_a$ be the cost of the splittable flow. 

We first give an overview of the main ideas; a succinct description of the algorithm
appears as Algorithm~\ref{diralg} below. 
Due to Theorem~\ref{rednthm}, we can work with the \lgdemd setting and assume that 
$d_t\geq 0.5d_{\max}$ for all $t\in T$. 
For each \sink $t\in T$, we write 
$d_t=0.5d_{\max}+\exc_t$, so $\exc_t\in[0,0.5d_{\max}]$.
For simplicity, we describe here (and in
Algorithm~\ref{diralg}) how to obtain a $(5,2)$-approximation in this \lgdemd setting
(Theorem~\ref{dirthm}), and discuss after Theorem~\ref{dirthm} how to improve this to a
$(3,2)$-approximation by slightly tweaking the approach; this improved approximation leads  
to Theorem~\ref{maindir}.

Our starting point is the following easy observation. 
Let $F=\supp(\by):=\{a\in A: \by_a>0\}$ be the support of $\by$. 
Suppose that 
for every arc $a\in F$, we have $\by_a\geq 0.5d_{\max}$; 
we say that $a$ a {\em $\by$-big arc}. 
We claim that then it is easy to obtain an unsplittable flow with the desired
cost and edge-congestion properties: we can delete arcs not in $F$, and use the
\dgg-algorithm to find an unsplittable flow $\tf$ supported on (a subset of) $F$ with
$\tf_a\leq \by_a+d_{\max}$ for 
all $a\in F$. But then since $\by_a\geq 0.5\cdot d_{\max}$ for all $a\in F$, we have 
$c^T\tf\leq 3\cdot c^T\by$.

Thus, the main obstacle to obtaining approximate cost preservation is presented by 
{\em $\by$-small arcs}, i.e., arcs $a\in F$ with $\by_a< 0.5\cdot d_{\max}$. 
However, if one could argue that $d_{\max}$ times the cost of the $\by$-small arcs is
bounded (i.e., $O(C)$), then, again we could simply utilize the \dgg algorithm.
Our chief insight is that {\em we can always engineer things to be in this 
desirable situation}, and in fact, where $d_{\max}$ times the cost of the entire support
is bounded. More precisely, we can always move to another splittable flow $\hy$ 
where: 
\begin{enumerate*}[label=(P\arabic*)] 
\item $d_{\max}\cdot c\bigl(\supp(\hy)\bigr)=O(C)$;
\label{smallcost}
\item $\hy_a\leq\by_a+O(d_{\max})$ for all arcs $a$; \label{capinc} 
\setcounter{capbullet}{\value{enumi}}
and
\item $c^T\hy=O(C)$. \label{costinc}
\setcounter{costbullet}{\value{enumi}}
\end{enumerate*}
The flow $\hy$ we obtain will actually satisfy some further properties, which includes
stronger versions of~\ref{capinc} and~\ref{costinc}.
\begin{enumerate*}[label=(P\arabic*), start=4]
\item $\hy$ will be a ``$2$-splittable flow'', which means that the demand of each \sink
$t$ is routed along at most $2$ paths, one carrying $0.5d_{\max}$ flow, and the other carrying
$\exc_t$ flow; 

\item 
we have the {\em two-sided} bound $|\hy_a-\by_a|\leq d_{\max}$ for all $a\in A$ 
(strengthening~\ref{capinc}) \label{ncapinc}; and

\item 
we have $c^T\hy\leq C$ (strengthening~\ref{costinc}). \label{ncostinc}
\end{enumerate*}

We now delve into some details about how we obtain $\hy$. 
The idea is fairly simple. 
Let $y'\leq\by$ be such that $y'$ routes $\exc_t$ flow
to each \sink $t\in T$. (This can be obtained in various ways; one way is by considering
the path-decomposition of $\by$ and scaling the flow sent on paths in $\Pc_t$ by
$\exc_t/d_t$, for each \sink $t\in T$.) Now $\by-y'$ is a splittable flow sending
$0.5\dmax$ flow to each \sink. Using integrality-property of flows, we can now ``round''
$\by-y'$ to obtain a $0.5d_{\max}$-integral flow $f$ sending $0.5d_{\max}$ units to
each \sink $t\in T$ such that $c^Tf\leq c^T(\by-y')$, and
$|f_a-(\by_a-y'_a)|\leq 0.5d_{\max}$ for all $a\in A$. 
Now $f$ is actually an unsplittable flow: it sends $0.5d_{\max}$
flow to each \sink $t\in T$ along a single path $\Pf_t\in\Pc_t$; 
that is, we have $f=0.5d_{\max}\sum_{t\in T}\chi^{\Pf_t}$. Let 
$g^{(1)}=\sum_{t\in T}(0.5d_{\max}-\exc_t)\chi^{\Pf_t}$ and 
$g^{(2)}=\sum_{t\in T}\exc_t\cdot\chi^{\Pf_t}$ be the flows that send, for each
$t\in T$, respectively $0.5\dmax-\exc_t$ and $\exc_t$ units of flow along $\Pf_t$. (Recall
that $\exc_t\in[0,0.5d_{\max}]$.) 

Now $y'+g^{(1)}$ is a splittable flow sending $0.5d_{\max}$ units to each $t\in T$. We can
again round this to a $0.5\dmax$-integral flow $h$ such that $c^Th\leq c^T(y'+g^{(1)})$,
and $|h_a-(y'_a+g^{(1)}_a)|\leq 0.5\dmax$ for all $a\in A$. Finally, we take 
$\hy=h+g^{(2)}$. 

It is easy to argue that $\hy$ has all the properties \ref{smallcost}--\ref{ncostinc}
stated above. Since $h$ sends $0.5d_{\max}$ flow unsplittably to each \sink, we have
that $\hy$ is a $2$-splittable flow. 
Observe that $\hy-\by=\bigl(h-(y'+g^{(1)})\bigr)+\bigl(f-(\by-y')\bigr)$, so we obtain
that $|\hy_a-\by_a|\leq d_{\max}$ and
and $c^T\bigl(\hy-\by)\leq 0$, showing~\ref{ncapinc} and~\ref{ncostinc}. Finally, 
every arc in the support of $\hy$ lies in $\supp(h)\cup \supp(f)$, and every arc in
$\supp(h)\cup\supp(f)$ carries at least $0.5\cdot d_{\max}$ flow, 
so 
$d_{\max}\cdot c\bigl(\supp(\hy)\bigr)\leq 2(c^Th+c^Tf)\leq 4C$.


\begin{algorithm}
{\small
\caption{\hfill \textnormal{// computing unsplittable flow in directed graphs}
\label{diralg}}
\begin{algorithmic}[1]
\Require min-cost \ssufp instance 
$\bigl(D=(V,A),\{c_a\}_{a\in A},s\in V,T\sse V,\{d_t\}_{t\in T}\bigr)$ with
$d_t\geq 0.5d_{\max}$ for all $t\in T$; 
splittable flow $\by\in\R_+^A$. 
(Recall that $D$ is a DAG and $c_a\geq 0$ for all $a\in A$.) 

\Ensure unsplittable flow $(\tf_P)_{P\in\Pc}$.

\State Let $\exc_t=d_t-0.5\dmax$ for all $t\in T$.

\State Let $y'\leq\by$ be such that it sends $\exc_t$ flow from $s$ to each 
\sink $t\in T$. 

\State {\bf\boldmath Rounding $\by-y'$ to a $0.5d_{\max}$-integral flow:}
Find a min-cost flow $f\in\R_+^A$ sending $0.5d_{\max}$ units of flow from $s$ to every
\sink $t\in T$, respecting
the lower bounds $\ell_a=\floor[{0.5d_{\max}}]{\by_a-y'_a}$ and
capacities $\mu_a=\ceil[{0.5d_{\max}}]{\by_a-y'_a}$
for all $a\in A$. 
(That is, we solve a min-cost flow problem with node demands 
$b_t=0.5d_{\max}$ for all $t\in T$, $b_s=-|T|\cdot 0.5d_{\max}$, and $b_v=0$ for all
$v\notin\{s\}\cup T$, and lower bounds $\ell_a$, capacities $\mu_a$, costs $c_a$, for all
$a\in A$.) 

Since all node demands and capacities are multiples of $0.5d_{\max}$, we
may assume that $f_a$ is a multiple of $0.5d_{\max}$ for all $a\in A$. 
\label{fdef}

\State Find a path-decomposition of $f$, so that for each $t\in T$, we have a path
$\Pf_t\in\Pc_t$ such that $f$ unsplittably routes $0.5d_{\max}$ along $\Pf_t$.

\State Let $g^{(1)}=\sum_{t\in T}(0.5\dmax-\exc_t)\chi^{\Pf_t}$ and 
$g^{(2)}=\sum_{t\in T}\exc_t\cdot\chi^{\Pf_t}$. Note that $g^{(1)}+g^{(2)}=f$.

\State {\bf\boldmath Rounding $y'+g^{(1)}$ to a $0.5d_{\max}$-integral flow:}
Find a min-cost $0.5\dmax$-integral flow $h\in\R_+^A$ sending $0.5d_{\max}$ units from $s$
to every $t\in T$, respecting 
the lower bounds $\ell_a=\floor[{0.5d_{\max}}]{y'_a+g^{(1)}_a}$ and
capacities $\mu_a=\ceil[{0.5d_{\max}}]{y'_a+g^{(1)}_a}$ for all $a\in A$.
\label{hdef}

\State Define $\hy=h+g^{(2)}$.
\label{hydef}

\State Run the \dgg algorithm on $\hy$ to obtain an unsplittable flow $\tf$ in $D$ with
$\supp(\tf)\sse\supp(\hy)$. 
\Return $\tf$.
\end{algorithmic}
}
\end{algorithm}

\begin{lemma} \label{hyprops}
The flow $\hy$ obtained in step~\ref{hydef} of Algorithm~\ref{diralg} satisfies the
following properties. 
\begin{flenumerate}[topsep=0.3ex, itemsep=0.1ex]
\item It is a $2$-splittable flow: it admits an (efficient) path-decomposition where 
$d_t$ flow is routed to each \sink $t\in T$ along at 
most two paths, one carrying $0.5\dmax$ flow, and the other carrying $\exc_t$ flow.

\item Properties~\ref{ncapinc} and~\ref{ncostinc} hold, i.e., 
$|\hy_a-\by_a|\leq d_{\max}$ for all $a\in A$, and $c^T\hy\leq C$.

\item We have $d_{\max}\cdot c\bigl(\supp(\hy)\bigr)\leq 4C$.
\end{flenumerate}
\end{lemma}

\begin{proof}
Part (a) follows because the path-decompositions of $h$ and $g^{(2)}$ yield the stated 
path-decomposition of $\hy$. Part (b) follows because we can write 
$\hy-\by=\bigl(h-(y'+g^{(1)})\bigr)+\bigl(f-(\by-y')\bigr)$, since 
$\hy=h+g^{(2)}=h+(f-g^{(1)})$. So given that $h$ is obtained by rounding $y'+g^{(1)}$,
and $f$ is obtained by rounding $\by-y'$, in steps~\ref{hdef} and~\ref{fdef} respectively,
and each of these may result in at most $\pm 0.5d_{\max}$ additive change in the flow on
an arc, and no increase in cost, we obtain that $|\hy_a-\by_a|\leq\dmax$ for all $a\in A$,
and $c^T(\hy-by)\leq 0$.

For part (c), we have $\supp(\hy)\sse\supp(h)\cup\supp(f)$. So 
\begin{alignat*}{1}
d_{\max}\cdot c\bigl(\supp(\hy)\bigr) & 
\leq d_{\max}\cdot c\bigl(\supp(h)\bigr)+d_{\max}\cdot c\bigl(\supp(f)\bigr) \\
& \leq 2c^Th+2c^Tf 
\tag{\small since $h_a\geq 0.5d_{\max}\ \forall a\in\supp(h)$, \quad 
$f_a\geq 0.5d_{\max}\ \forall a\in\supp(f)$} \\
& \leq 2c^T\bigl(y'+g^{(1)}\bigr)+2c^T(\by-y')\leq 2c^T\by+2c^Tf\leq 4C. \qedhere
\end{alignat*}
\end{proof}

\begin{theorem} \label{dirthm}
The flow $\tf$ returned by Algorithm~\ref{diralg} is an unsplittable flow satisfying
$c^T\tf\leq 5\cdot c^T\by$ and $\tf_a-\by_a\leq 2d_{\max}$ for all $a\in A$.
\end{theorem}

\begin{proof}
This follows readily from Lemma~\ref{hyprops} and the guarantee of the \dgg algorithm. 
Recall that $C=c^T\by$. By Lemma~\ref{hyprops} (b), we have $c^T\hy\leq C$.
The \dgg algorithm ensures that $\tf_a\leq\hf_a+d_{\max}$, so we have
$\tf_a\leq\by_a+2d_{\max}$ for all $a\in A$, by part (b) of Lemma~\ref{hyprops}.
Also, $c^T\tf\leq c^T\hf+d_{\max}\cdot c\bigl(\supp(\hf)\bigr)\leq 5C$ by parts (b) and
(c) of Lemma~\ref{hyprops}.
\end{proof}

\begin{proof}[Improvement to $(3,2)$-approximation for \lgdemd-instances and proof of
    Theorem~\ref{maindir}] 
In the analysis above, we over-count the cost of edges in
$\supp(h)\cap\supp(f)$. We can avoid this and account for
$d_{\max}\cdot c\bigl(\supp(h)-\supp(f)\bigr)$ by tailoring a cost function that allows us
to fold this term into the cost of $h$. The only change to Algorithm~\ref{diralg} is
in step~\ref{hdef}: define $\tc_a=c_a$ if $a\in\supp(f)$ and $\tc_a=3c_a$ otherwise, and
we now round $y'+g^{(1)}$ to a minimum $\tc$-cost flow $h$ (routing $0.5d_{\max}$ flow
to all \sinks and respecting the same lower bound and capacities). 

Observe that 
$\tc^Th=c^Th+\sum_{a\in\supp(h)-\supp(f)}2c_ah_a\geq c^Th+d_{\max}\cdot c\bigl(\supp(h)-\supp(f)\bigr)$ 
and $\tc^T\bigl(y'+g^{(1)}\bigr)\leq 3c^Ty'+c^Tg^{(1)}$.
We have 
\begin{equation*}
\begin{split}
c^T\tf & \leq c^Th+c^Tg^{(2)}+d_{\max}\cdot c\bigl(\supp(h)-\supp(f)\bigr)
+d_{\max}\cdot c\bigl(\supp(f)) \\
& \leq\tc^Th+c^Tg^{(2)}+2c^Tf \leq\tc^T\bigl(y'+g^{(1)}\bigr)+c^Tg^{(2)}+2c^Tf \\
& \leq 3c^Ty'+3c^Tf\leq 3c^T\by.
\end{split}
\end{equation*}
So we obtain a $(3,2)$-approximation algorithm for \lgdemd instances. Combining this with
Theorem~\ref{rednthm}, we obtain a 
$(3,4)$-approximation algorithm for all instances, proving Theorem~\ref{maindir}.
\end{proof}

\subsection{\boldmath Refinement: cost-preserving $2$-splittable flow with $\pm d_{\max}$
  edge-congestion error} \label{twosplit}
By Lemma~\ref{hyprops}, the $2$-splittable flow $\hy$ obtained in step~\ref{hydef} of
Algorithm~\ref{diralg} achieves a two-sided $(1,1)$-approximation for \lgdemd
instances. 
Using the reduction described in Theorem~\ref{rednthm}, this implies that one can
(efficiently) obtain a $2$-splittable flow that achieves a two-sided $(1,2)$-approximation
for all instances. In this section, we show that this can be improved to a {\em two-sided
$(1,1)$-approximation} (for all instances). 
Thus, we show that a relaxation of 
the MS-conjecture for min-cost \ssufp~\cite{MorellS22} (which strengthens
Goemans' conjecture) holds, wherein we obtain {\em cost-preservation and 
edge-congestion error of $\pm d_{\max}$}, but with a $2$-splittable flow instead
of an unsplittable flow. 
Since cost-preservation and/or edge-congestion error of $\pm d_{\max}$ cannot be achieved
with unsplittable flows (since the Goemans' conjecture and the unweighted MS-conjecture 
do not hold), 
the relaxation to $2$-splittable flows is, in a sense, the minimal relaxation possible in
terms of the flow structure (i.e., its path-decomposition), 
if we seek cost-preservation, and edge-congestion error of $\pm d_{\max}$.

The idea is that instead of decomposing the instance upfront into \lgdemd instances as in  
the proof of Theorem~\ref{rednthm}, we now directly build the $2$-splittable flow by,
roughly speaking, combining the approach used in Algorithm~\ref{diralg} with the approach
of~\cite{MorellS22} leading to Theorem~\ref{skutellathm}. 
We now write $d_t=\hd_t+\exc_t$, where $\hd_t$ is the largest number of the form
$\dmax/2^j$ that is {\em strictly smaller} than $d_t$; clearly 
$0.5d_t\leq\hd_t\leq 0.5d_{\max}$, 
and so $\exc_t\leq\hd_t$.
Instead of considering each $\hd_t$ value separately, we {\em simultaneously}
consider all these values, and use Theorem~\ref{skutellathm} to round a splittable flow
sending $\hd_t$ units to each \sink $t$ to an unsplittable flow of no greater cost,
with two-sided error bounds of $0.5d_{\max}$ on the edge-congestion vector. 
This replaces the $0.5\dmax$-integral-flow computation in steps~\ref{fdef} and~\ref{hdef}
of Algorithm~\ref{diralg}. Given this, the remaining steps proceed in much the same
fashion as in Algorithm~\ref{diralg}.

\begin{algorithm}
{\small
\caption{\hfill \textnormal{// computing a $2$-splittable flow}
\label{refinealg}}
\begin{algorithmic}[1]
\Require min-cost \ssufp instance 
$\bigl(D=(V,A),\{c_a\}_{a\in A},s\in V,T\sse V,\{d_t\}_{t\in T}\bigr)$; 
splittable flow $\by\in\Z_+^A$. 

\Ensure $2$-splittable flow $\hf$.

\State For each $t\in T$, define $\hd_t:=d_{\max}/2^{1+\floor{\log_2(d_{\max}/d_t)}}$, which is
the largest value of the form $d_{\max}/2^j$ that is smaller than $d_t$; 
let $\exc_t=d_t-\hd_t$.
Note that $\hd_t\geq d_t/2$, and so $\exc_t\leq \hd_t$ for all $t\in T$.

\State Let $\hd_{\max}:=\max_{t\in T}\hd_t$. 
(Note that $\hd_{\max}\leq 0.5\cdot d_{\max}$.) 

\State Let $y'\leq\by$ be such that it sends $\exc_t$ flow from $s$ to each 
\sink $t\in T$. 

\State {\bf\boldmath Rounding $\by-y'$ to an unsplittable flow:}
Use Theorem~\ref{skutellathm} on the instance 
$\bigl(D,\{c_a\},s\in V,T\sse V,\{\hd_t\}\bigr)$ with splittable
flow $\by-y'$
to obtain an unsplittable flow $f$ with
path-decomposition $\{\Pf_t\}_{t\in T}$ such that: 
(i) $f$ sends $\hd_t$ flow along path $\Pf_t\in\Pc_t$ to each \sink $t\in T$,
(ii) $c^Tf\leq c^T(\by-y')$; and
(iii) $|f_a-(\by_a-y'_a)|\leq \hd_{\max}$ for all $a\in A$.
\label{newfdef}


\State Let $g^{(1)}=\sum_{t\in T}(\hd_t-\exc_t)\chi^{\Pf_t}$ and 
$g^{(2)}=\sum_{t\in T}\exc_t\cdot\chi^{\Pf_t}$. Note that $g^{(1)}+g^{(2)}=f$.

\State {\bf\boldmath Rounding $y'+g^{(1)}$ to an unsplittable flow:}
Use Theorem~\ref{skutellathm} on the instance 
$\bigl(D,\{c_a\},s\in V,T\sse V,\{\hd_t\}\bigr)$ with splittable
flow $y'+g^{(1)}$ to obtain an unsplittable flow $h$ with
path-decomposition $\{\Ph_t\}_{t\in T}$ such that:
(i) $h$ sends $\hd_t$ flow along path $\Ph_t\in\Pc_t$ to each \sink $t\in T$,
(ii) $c^Th\leq c^T(y'+g^{(1)})$; and
(iii) $|h_a-(y'_a+g^{(1)}_a)|\leq \hd_{\max}$ for all $a\in A$.
\label{newhdef}

\State \Return $\hy=h+g^{(2)}$, where the flow for each \sink $t\in T$ is routed by
sending $\hd_t$ units along $\Ph_t$ and $\exc_t$ units along $\Pf_t$.
\label{newhydef}
\end{algorithmic}
}
\end{algorithm}

\begin{theorem} \label{hyrefinethm}
The flow $\hy$ obtained by Algorithm~\ref{refinealg} is a $2$-splittable flow 
satisfying the following properties. 
\begin{flenumerate}[itemsep=0.1ex]
\item We have $c^T\hy\leq c^T\by$, and $|\hy_a-\by_a|\leq d_{\max}$ for all $a\in A$;
this proves Theorem~\ref{intro-twosplit}.
\item We have $\sum_{t\in T}d_tc(\Pf_t)\leq 2\cdot c^T\by$.
\end{flenumerate}
\end{theorem}

\begin{proof}
We have
$\hy-\by=\bigl(h-(y'+g^{(1)})\bigr)+\bigl(f-(\by-y')\bigr)$, since 
$\hy=h+g^{(2)}=h+(f-g^{(1)})$. So by properties (ii) and (iii) of the flows $f$ and $h$
stated in steps~\ref{newfdef} and~\ref{newhdef} respectively, 
we obtain that $|\hy_a-\by_a|\leq 2\cdot \hd_{\max}$ for all $a\in A$,
and $c^T(\hy-by)\leq 0$.
Finally, by definition, $\hd_t\leq 0.5\cdot d_{\max}$ for all $t\in T$, so
$\hd_{\max}\leq 0.5\cdot d_{\max}$. This proves part (a).

For part (b), we have 
$\sum_{t\in T}d_t c(\Pf_t)\leq\sum_{t\in T}2\hd_t\cdot c(\Pf_t)=2c^Tf\leq 2c^T(\by-y')$.
\end{proof}

We remark that the $2$-splittable flow returned by Algorithm~\ref{refinealg} will not, in
general, be integral, even if all $\{d_t\}$ demands are integral.

\section{\boldmath Cost-preserving unsplittable flow with $\pm O(\log k)d_{\max}$
  edge-congestion error} \label{logksec}
We now describe an algorithm that rounds a splittable flow to an unsplittable
flow with two-sided $O(\log k)\cdot d_{\max}$ error in the edge congestion (see
Algorithm~\ref{logkalg} and Theorem~\ref{logkthm}). 
(Recall that $k=|T|$.) Utilizing then
the reduction from~\cite{SwamyTVZ26}, we can obtain an unsplittable flow of 
{\em cost at most that of the splittable flow}, also with $\pm O(\log k)\cdot d_{\max}$
edge-congestion error (Theorem~\ref{costlogk}). A key step towards obtaining this result
is to show that one can route half the \sinks incurring $\pm O(d_{\max})$ edge-congestion
error. Interestingly, this step also provides an alternate way of obtaining an
$\bigl(O(1),O(1)\bigr)$-approximation for instances where all demands are $\Omega(\dmax)$,
and hence for arbitrary instances due to Theorem~\ref{rednthm}, 
albeit the constants are worse than the $(3,4)$-approximation obtained in
Section~\ref{dir}.   
In Section~\ref{tradeoffsec}, we show that by slightly tweaking our algorithm, one can
improve the edge-congestion error by sacrificing a ``limited amount of unsplittability''
(see Theorem~\ref{numpaths}).  

We may assume without loss of generality that $k=|T|$ is a power of $2$. This can be
ensured, for instance, by adding a dummy node $t^*$, arc $(s,t^*)$ with cost $0$,
creating $N=2^{\ceil{\log_2 k}}-k\leq k$ new \sinks co-located at $t^*$ each with
demand $d_{\max}$, and modifying the input splittable flow by sending $N\cdot d_{\max}$
flow on arc $(s,t^*)$.  
Clearly, a (two-sided) $(\al,\beta)$-approximation for the new instance yields the same
(two-sided) approximation for the original instance. More precisely, this holds if
$\al,\beta$ do not depend on $k$; 
otherwise, we obtain a (two-sided)
$\bigl(\al(k+N),\beta(k+N)\bigr)$-approximation for the original instance with $k$ \sinks. 
In particular, $\pm O(\log(\text{no. of \sinks}))$ edge-congestion error for the new
instance (that we are aiming for) translates to $\pm O(\log k)$ edge-congestion error for
the original instance with $k$ \sinks.  
Therefore, in the sequel we assume that $k=|T|$ is a power of $2$.

Throughout this section, 
we assume that $d_t\geq\thresh:=\frac{2d_{\max}}{3}$ for all $t\in T$; that is, we have a
\lgdemd[{\frac{2}{3}}]-instance.  
By Theorem~\ref{rednthm}, if we have an (two-sided) $(\al,\beta)$-approximation for these
instances, then one can obtain 
an (two-sided) $(\al,3\beta)$-approximation for general instances. 
Let $\exc_t=d_t-\thresh$ for all $t\in T$. 
As before, let $\by$ be the input splittable flow, and $C=c^T\by$.

At a high level, similar to Algorithm~\ref{diralg}, we
will again compute some $\Omega(d_{\max})$-integral flows, and use these to obtain a more
structured flow with $\pm O(d_{\max})$ edge-congestion error. 
This structured flow will route $|T|/2$ \sinks unsplittably, and route the
remaining \sinks in a $2$-splittable fashion. 
Since we want to route the {\em entire} demand of some \sinks
unsplittably, it will not be enough to route only some fraction of $d_{\max}$ flow
unsplittably. An alternative would be to route $d_{\max}$-demand to some \sinks; 
note that $d(T)\geq \frac{2|T|}{3}\cdot d_{\max}$, so one can always find a
$d_{\max}$-integral flow that routes $d_{\max}$ units to roughly $\frac{2|T|}{3}$ \sinks,
while incurring $\pm d_{\max}$ edge-congestion error. However, routing demand more than
$d_t$ to a \sink $t\in T$ is also problematic: in order to iterate and satisfy the
remaining \sinks, we need to argue that there is a suitable splittable flow for the
remaining \sinks. In effect, this involves transferring 
the excess $d_{\max}-d_t$ demand from \sinks $t$ that receive $d_{\max}$ demand to \sinks
that receive $0$ demand, without incurring more than $O(d_{\max})$ edge-congestion error,
but this may not be possible.
So we need a more refined approach. 

We aggregate \sinks around some ``centers,'' and
find a $2\thresh$-integral flow $f$ that routes $2\thresh$ units (unsplittably)
from $s$ to each center, while incurring $\pm O(\thresh)$ 
edge-congestion error.  This \sink-center aggregation will satisfy some key properties. 
Let $|T|=2q$. We will
create triplets $(u,v;r)$, denoting that \sinks $u,v$ are aggregated around (or assigned
to) center $r$, and find $r\leadsto u$ and $r\leadsto v$ paths $P_{r,u}$, $P_{r,v}$
that will be used to redirect (portions of the) flow routed from $s$ to $r$, to $u$ 
and $v$ respectively. We do this in such a way that the $P_{r,u}$ paths across all
triplets are edge-disjoint.
%
Let $\tset=\{(u_1,v_1;r_1), \ldots, (u_q,v_q;r_q)\}$; if $(u,v;r)\in\tset$, we
say that $u$ and $v$ are assigned to center $r$.

We next find a $\thresh$-integral flow routing $\thresh$ total units of flow to each pair
of \sinks assigned to a center, as follows. 
Let $f=\sum_{(u,v;r)\in\tset}2\thresh\cdot\chi^{\Pf_r}$, where $\Pf_r$ is the 
$s\leadsto r$ path used in $f$ to route $2\thresh$ units to center $r$.
Define $g^{(1)}=\sum_{(u,v;r)\in\tset}(\thresh+\exc_u+\exc_v)\cdot\chi^{\Pf_r}$ and 
$g^{(2)}=\sum_{(u,v;r)\in\tset}(\thresh-\exc_u-\exc_v)\cdot\chi^{\Pf_r}$. 
Clearly, $g^{(1)}+g^{(2)}=f$.
Note that $\exc_t\leq\thresh/2$ for all $t\in T$ since $\thresh=\frac{2d_{\max}}{3}$, so
$g^{(2)}\geq 0$. 
Consider the flow 
$y''=y'+g^{(2)}+\sum_{(u,v;r)\in\tset}\bigl((0.5\thresh-\exc_u)\cdot\chi^{P_{r,u}}+(0.5\thresh-\exc_v)\chi^{P_{r,v}}\bigr)$.
This flow sends $0.5\cdot\thresh$ units to each \sink, and so $\thresh$ units of flow to
each \sink-pair $\{u,v\}$, where $(u,v;r)\in\tset$. 
It follows that one can obtain a $\thresh$-integral flow $h$ routing $\thresh$ units to the
pair $\{u,v\}$ for every $(u,v;r)\in\tset$, 
where the flow on each arc $a$ is $y''_a\pm\thresh$.

Finally, we use $f$, $h$, and the $P_{r,u}, P_{r,v}$ paths corresponding
to triplets $(u,v;r)\in\tset$ to obtain a partial unsplittable flow routing half the
\sinks and a splittable flow---in fact a $2$-splittable flow---for the remaining
\sinks. For each $(u,v;r)$, the flow $h$ sends $\thresh$ units to exactly one \sink in
$\{u,v\}$. Let $R_2\sse T$ denote the \sinks receiving $\thresh$ units of flow in $h$, and
$R_1=T-R_2$. 
We take the flow $g^{(1)}$, and for each $(u,v;r)\in\tset$, route $\thresh+\exc_t$ units
along $P_{r,t}$ to the terminal $t\in\{u,v\}\cap R_1$, and $\exc_{t'}$ units along
$P_{r,t'}$ to the terminal $t'\in\{u,v\}\cap R_2$. 
Add $h$ to the resulting flow, to obtain $\hy$.
Then, by construction, $\hy$ routes (the entire demand of) every \sink
$t\in R_1$ unsplittably (along $\Pf_r$ and then $P_{r,t}$, where $r$ is the center to
which $t$ is assigned),
and every \sink in $R_2$ along at most $2$ paths. Also, we have
$|\hy_a-\by_a|=O(\thresh)=O(d_{\max})$. Now we can extract the unsplittable flow
for \sinks in $R_1$, and iterate with the remaining portion of $\hy$ and \sink set
$R_2$. This yields the $\pm O(\log k)\cdot d_{\max}$ edge-congestion error guarantee. 

The $\bigl(O(1),O(1)\bigr)$-approximation follows because if we take $f$ and $h$ to
minimum-cost $2\thresh$- and $\thresh$-integral flows respectively, then one
can infer that $\hy$ has cost $O(C)$ and 
$d_{\max}\cdot c\bigl(\supp(\hy)\bigr)=O(C)$. So running the \dgg algorithm on $\hy$ 
yields an unsplittable flow with the $\bigl(O(1),O(1)\bigr)$-approximation guarantee
(see Theorem~\ref{altapx}). 


\begin{algorithm}
{\small
\caption{\hfill \textnormal{// unsplittable flow with $\pm O(\log k)\cdot d_{\max}$
    edge-congestion error} 
\label{logkalg}}
\begin{algorithmic}[1]
\Require \ssufp instance $\bigl(D=(V,A),s\in V,T\sse V,\{d_t\}_{t\in T}\bigr)$ 
where $|T|$ is a power of $2$ and
$d_t\geq\thresh:=\frac{2d_{\max}}{3}$ for all $t\in T$; splittable flow $\by\in\R_+^A$.

\Ensure unsplittable flow $(\tf_P)_{P\in\Pc}$.


\State Initialize $y^{(1)}\assign\by$, $\ts\assign T$, $i\assign 1$. 
Let $\exc_t=d_t-\thresh$ for all $t\in T$.

\While{$\ts\neq\es$} \Comment{Start of iteration $i$; we maintain that $y^{(i)}$ is a
splittable flow for $\ts$}
\label{loopstart}

\If{$|\ts|=1$}
\State Let $\ts=\{t\}$. Choose an $s\leadsto t$ path, and let $\tf^{(i)}$ be the unsplittable
flow that sends $d_t$ units along this path. 
Set $R_1=R$, and $y^{(i+1)}\assign\vec{0}$. \label{basestep}

\Else
\State Let $y'\leq y^{(i)}$ be such that $y'$ routes $\exc_t$ flow to each \sink
$t\in\ts$. 
\label{ypdefstep}

\State Obtain a $\thresh$-integral flow $z\in\R_+^A$ by solving a flow-feasibility
problem that routes $\thresh$ units of flow from $s$ to every \sink in $\ts$,
respecting the lower bounds and capacities
$\ell_a=\floor[{\thresh}]{y^{(i)}_a-y'_a}$, $\mu_a=\ceil[{\thresh}]{y^{(i)}_a-y'_a}$
for all $a\in A$. 
\label{zdefstep}


\State Let $\spT\sse\supp(z)$ be a minimal arborescence rooted out of $s$ spanning $\ts$. 
For nodes $u,v\in\spT$, where $u$ is an ancestor of $v$ in $\spT$, let $\spT_{u,v}$ denote
the $u\leadsto v$ path in $\spT$. Let $q=|\ts|/2$.
\label{arbdefstep}

\State 
Use the procedure described in Lemma~\ref{aggreg} to find a set of triplets 
$\tset=\bigl\{(u_1,v_1;r_1),\ldots,(u_q,v_q;r_q)\bigr\}\sse\ts\times\ts\times V(\spT)$, 
such that: 
(a) every $t\in\ts$ appears in exactly one triplet in $\tset$; 
(b) for every $(u,v;r)\in\tset$, we have that $r$ is the least common ancestor of $u$ and
$v$ in $\spT$; and 
(c) for any two triplets $(u,v;r), (u',v';r')\in\tset$, any $t\in\{u,v\}$,
$t'\in\{u',v'\}$, the paths $\spT_{r,t}$ and $\spT_{r',t'}$ are edge disjoint.  
\label{aggregstep}

\State For $(u,v;r)\in\tset$, set $\sg(u)=\sg(v)=r$; 
we say that $u, v$ are assigned to center $r$. 
Note that the multiple triplets in $\tset$ could have the same center, and the center
could be $s$.

\State For all $u\in\ts$, set $\Ppr_{u}\assign\spT_{\sg(u),u}$. 
We adopt the convention that if $\sg(u)=u$, then $\Ppr_u$ is the null vector and
then $\chi^{\Ppr_u}=\vec{0}$. 

\State 
Let $z'=z-\sum_{u\in\ts}\thresh\cdot\chi^{\Ppr_{u}}$.
We argue in Lemma~\ref{fdeflem} that $z'\geq 0$.
\label{zpdefstep}

\State Obtain a $2\thresh$-integral flow $f\in\R_+^A$ by solving a flow-feasibility
problem that sends 
$\thresh\cdot\bigl|\{u\in\ts: \sg(u)=w\}\bigr|=2\thresh\cdot\bigl|\{(u,v;r)\in\tset: r=w\}\bigr|$ 
flow from $s$ to each node $w\in V-\{s\}$, 
respecting the lower bounds and capacities
$\ell_a=\floor[{2\thresh}]{z'_a}$, $\mu_a=\ceil[{2\thresh}]{z'_a}$
for all $a\in A$. 
(Lemma~\ref{fdeflem} shows that this flow problem is feasible.)
\label{fdefstep}

\State Find a path-decomposition of $f$, so that for each $(u,v;r)\in\tset$, we have a
path $\Pf_r\in\Pc_r$ such that $f$ unsplittably routes $2\thresh$ units along $\Pf_r$. 
If $r=s$, then $\Pf_r$ is the null vector and $\chi^{\Pf_r}=\vec{0}$. 
\label{fpath}

\State Define $g^{(1)}=\sum_{(u,v;r)\in\tset}(\thresh+\exc_u+\exc_v)\cdot\chi^{\Pf_r}$ and 
$g^{(2)}=\sum_{(u,v;r)\in\tset}(\thresh-\exc_u-\exc_v)\cdot\chi^{\Pf_r}$. 
\label{fdecomp}

\Statex \LeftComment{Steps~\ref{hdefstart}--\ref{hdefend} describe how to compute a
$\thresh$-integral flow $h\in\R_+^A$ routing $\thresh$ units from $s$ in total to the pair
$\{u,v\}$ for every $(u,v;r)\in\tset$.} 

\State 
Let $y''=y'+g^{(2)}+\sum_{u\in\ts}(0.5\thresh-\exc_u)\cdot\chi^{\Ppr_u}$.
\label{hdefstart}

\State Create a digraph $D'$ obtained by appending the following nodes and arcs to $D$: for each
$(u,v;r)\in\tset$, we add a node $t_{uv}$, and arcs $(u,t_{uv})$, $(v,t_{uv})$.
Solve a flow-feasibility problem on the digraph $D'$ 
that sends $\thresh$ units from $s$ to $t_{uv}$ for every $(u,v;r)\in\tset$, 
respecting the lower bounds and capacities 
$\ell_a=\floor[{\thresh}]{y''_a}$, $\mu_a=\ceil[{\thresh}]{y''_a}$ for all $a\in A$, and
$\ell_{u,t_{uv}}=\ell_{v,t_{uv}}=0$, $\mu_{u,t_{uv}}=\mu_{v,t_{uv}}=\thresh$ for all $(u,v;r)\in\tset$.
(Lemma~\ref{hdeflem} shows that this flow problem is feasible.)

\State Let $h'\in\R_+^{A(D')}$ be the $\thresh$-integral flow obtained.
Let $h$ be $h'$ restricted to the arcs of $D$. \label{hpdefstep}\label{hdefend}

\State Let 
$R_1=\bigcup_{(u,v;r)\in\tset}\bigl\{w\in\{u,v\}: h'_{w,t_{uv}}=0\bigr\}$ and 
$R_2=\bigcup_{(u,v;r)\in\tset}\bigl\{w\in\{u,v\}: h'_{w,t_{uv}}=\thresh\bigr\}$.

\State Let $\tf^{(i)}=\sum_{u\in R_1}d_u\cdot\bigl(\chi^{\Pf_{\sg(u)}}+\chi^{\Ppr_{u}}\bigr)$.
Let $y^{(i+1)}=\sum_{v\in R_2}\exc_v\cdot\bigl(\chi^{\Pf_{\sg(v)}}+\chi^{\Ppr_{v}}\bigr)+h$.
\label{newflowdef}
\EndIf

\State Update $\ts\assign \ts-R_1$, $i\assign i+1$. 
\label{update}
\EndWhile

\State Let $i^*\assign i-1$. 
\Return the unsplittable flow $\tf:=\tf^{(1)}+\tf^{(2)}+\ldots+\tf^{(i^*)}$.
\end{algorithmic}
}
\end{algorithm}

\paragraph{Analysis.}
We begin with Lemma~\ref{aggreg}, which shows how to aggregate \sinks around centers and
obtain the triplets in step~\ref{aggregstep}. Next, in Lemmas~\ref{fdeflem} and
Lemma~\ref{hdeflem}, we argue that the flow-feasibility problems in steps~\ref{fdefstep}
and~\ref{hpdefstep} respectively are feasible, and prove some properties of the flows
computed in these steps. When proving these, we assume that the invariant
in step~\ref{loopstart} holds, without explicitly mentioning this in the lemma statements.   

Lemma~\ref{iterinv} then proves the key result that the invariant stated in
step~\ref{loopstart} holds, and that 
the edge-congestion error increases by $\pm O(d_{\max})$ in the iteration. 
Given this, the $\pm O(\log k)\cdot d_{\max}$ edge-congestion error for the unsplittable
flow returned readily follows (Theorem~\ref{logkthm}).

Theorem~\ref{altapx} shows that for
min-cost \ssufp, if we modify Algorithm~\ref{logkalg} by returning min-cost flows in
steps~\ref{zdefstep}, \ref{fdefstep}, \ref{hpdefstep}, then the combined flow 
$\hy=\tf^{(1)}+y^{(2)}$ obtained after one iteration is a $2$-splittable flow of cost
$O(C)$, with $d_{\max}\cdot c\bigl(\supp(\hf)\bigr)-O(C)$; 
hence, running the \dgg algorithm on $\hy$ yields an $\bigl(O(1), O(1)\bigr)$-approximate
unsplittable flow. 

\begin{lemma} \label{aggreg}
Let $\spT\sse\supp(z)$ be a minimal arborescence rooted out of $s$ spanning the $\ts$,
as in step~\ref{arbdefstep}.  
Let $q=|\ts|/2$. 
We can find a set of $q$ triplets $\tset\sse\ts\times\ts\times V(\spT)$ such that:
\begin{flenumerate}[itemsep=0.1ex]
\item every $t\in\ts$ appears in exactly one triplet in $\tset$; 
\item for every $(u,v;r)\in\tset$, we have that $r$ is the least common ancestor of $u$ and
$v$ in $\spT$; and 
\item for any two triplets $(u,v;r), (u',v';r')\in\tset$, any $t\in\{u,v\}$,
$t'\in\{u',v'\}$, the paths $\spT_{r,t}$ and $\spT_{r',t'}$ are edge disjoint.  
\end{flenumerate}
\end{lemma}

\begin{proof}
Recall that for two nodes $u,v\in\spT$, where $u$ is an ancestor of $v$, $\spT_{u,v}$
denotes the $u\leadsto v$ path in $\spT$.
We iteratively add triplets to $\tset$. Initialize $Z\assign\spT$, and $Q\assign\ts$. 
We maintain the invariant that $Z$ is a minimal subgraph of $\spT$ that corresponds to an
arborescence rooted out of $s$ spanning all the \sinks in $Q$. 
Note that for any \sink $t\in Q$, the $s\leadsto t$ path in $Z$ is the same as
$\spT_{s,t}$. 
Consequently, for any two \sinks $u,v\in Q$, their least common ancestor (lca) in $Z$ is
the same as their lca in $\spT$. 

While $|Q|\geq 2$, we perform the following steps.
Let $w$ be a deepest node of $Z$ such that the subtree of $Z$ rooted at $w$ contains at
least two nodes from $Q$; that is, no descendant of $w$ has this property. 
Let $u,v\in Q$ belong to the subtree rooted at $w$. We add the triplet $(u,v;w)$ to
$\tset$. Note that $w$ is the lca of $u$ and $v$ in $Z$, since otherwise
some descendant $w'$ of $w$ would have the property that the subtree rooted at $w'$
contains at least two nodes from $Q$.
We update $Z$ to $Z-\spT_{w,u}-\spT_{w,v}$, update $Q$ to $Q-\{u,v\}$, and continue. 

By construction, we satisfy properties (a)--(c).
We need to show that we maintain the stated invariant and we continue for $q$
iterations. 
We argue that we maintain that $Z$ is an out-arborescence spanning $Q$. 
This follows from the choice of $w$. 
Suppose there is some \sink $t\in Q-\{u,v\}$ such that there is no $s\leadsto t$ path in 
$Z-\spT_{w,u}-\spT_{w,v}$. This can only happen if $\spT_{s,t}$ and
$(\spT_{w,u}\cup\spT_{w,v})$ share some edge, which implies that $\spT_{s,t}$ contains
some node $w'$ that is a descendant of $w$. But then the subtree of $Z$ rooted at $w'$
contains at least two nodes from $Q$, $t$ and one of $\{u,v\}$, which contradicts the
choice of $w$. This shows that $Z-\spT_{w,u}-\spT_{w,v}$ is an out-arborescence spanning
$Q-\{u,v\}$. The minimality of $Z-\spT_{w,u}-\spT_{w,v}$ follows from the minimality of
$Z$.  
\end{proof}

\begin{lemma} \label{fdeflem}
The vector $z'=z-\sum_{u\in\ts}\thresh\cdot\chi^{\Ppr_{u}}$
defined in step~\ref{zpdefstep} is nonnegative, and 
a feasible solution to the flow-feasibility problem defined in step~\ref{fdefstep}. 
\end{lemma}

\begin{proof}
It is immediate that $z'$ satisfies the arc lower bounds and capacities in the
flow-feasibility problem. 
We argue that $z'\geq 0$ and that
$z'\bigl(\dt^{\into}(w)\bigr)-z'\bigl(\dt^{\out}(w)\bigr)$ is
$-\thresh\bigl|\{u\in\ts: \sg(u)\neq s\}\bigr|$ if $w=s$, and is
$\thresh\cdot\bigl|\{u\in\ts: \sg(u)=w\}\bigr|$ for all $w\in V-\{s\}$, 

We have $z_a\geq\thresh$ for all $a\in\supp(z)$ as $z$ is $\thresh$-integral. Also, by
Lemma~\ref{aggreg} (b), (c), (d) we have that the paths $\Ppr_{u}$ are pairwise
edge-disjoint for all $u\in\ts'$.
It follows that $z'\geq 0$.

The flow $z$ sends $\thresh$ units of flow to each \sink in $\ts$, i.e.,
$z\bigl(\dt^{\into}(w)\bigr)-z\bigl(\dt^{\out}(w)\bigr)$ is $\thresh$ if $w\in\ts$,
$-\thresh|\ts|$ if $w=s$, and $0$ otherwise.
For each $u\in\ts$, the vector $z_u=\thresh\cdot\chi^{\Ppr_{u}}$ routes $\thresh$ units from
$\sg(u)$ to $u$; that is, $z_u\bigl(\dt^{\into}(w)\bigr)-z_u\bigl(\dt^{\out}(w)\bigr)$ is
$0$ if $\sg(u)=u$, and otherwise is $-\thresh$ if
$w=\sg(u)$, $\thresh$ if $w=u$, and $0$ for all $w\in V-\{\sg(u),u\}$.
It follows that $z'=z-\sum_{u\in\ts'}z_u$ satisfies that
$z'\bigl(\dt^{\into}(w)\bigr)-z'\bigl(\dt^{\out}(w)\bigr)$ is 
$-\thresh\cdot\bigl|\{u\in\ts: \sg(u)\neq s\}\bigr|$ if $w=s$, and is
$\thresh\cdot\bigl|\{u\in\ts: \sg(u)=w\}\bigr|$ otherwise.
\end{proof}

\begin{lemma} \label{hdeflem}
The flow-feasibility problem defined in step~\ref{hpdefstep} is feasible.
\end{lemma}

\begin{proof}
Recall the vector 
$y''=y'+g^{(2)}+\sum_{u\in\ts}(0.5\thresh-\exc_u)\cdot\chi^{\Ppr_{u}}$
defined in step~\ref{hdefstart}. Note that $y''\in\R_+^A$.
Consider the vector $\kp\in\R_+^{A(D')}$ given by $\kp_a=y''_a$ for all $a\in A$,
and $\kp_{u,t_{uv}}=\kp_{v,t_{uv}}=0.5\thresh$ for all $(u,v;r)\in\tset$.
We claim that $\kp$ is a feasible solution to the flow problem in step~\ref{hpdefstep}.

It is immediate that $\kp$ satisfies the arc lower bounds and capacities. It is also
immediate that for every $(u,v;r)\in\tset$, node $t_{uv}$ receives $\thresh$ units of
inflow under $\kp$. So it suffices to argue that $y''$ is a flow that sends $0.5\thresh$
units from $s$ to each \sink $u\in\ts$. 

By definition, $y'$ sends $\exc_u$ units from $s$
to each \sink $t\in\ts$, and $g^{(2)}$ sends $\thresh-\exc_u-\exc_v$ units from $s$ to
$r$, for every triplet $(u,v;r)\in\tset$.
The vector $\sum_{u\in\ts}(0.5\thresh-\exc_u)\cdot\chi^{\Ppr_{u}}$
corresponds to a flow that sends, for each $(u,v;r)\in\tset$, $0.5\thresh-\exc_u$ units
from $r$ to $u$, and $0.5\thresh-\exc_v$ units from $r$ to $v$.
Putting everything together, we obtain that $y''$ sends $0.5\thresh$ units from $s$ to
each \sink $u\in\ts$. 
\end{proof}

\begin{lemma} \label{iterinv}
Consider any iteration $i\in[i^*]$ of the while loop in step~\ref{loopstart}.
Assume that $y^{(i)}$ is a splittable flow for the \sink-set $\ts$ at the beginning of the
iteration. 
Then, 
\begin{flenumerate}[itemsep=0.1ex]
\item $\tf^{(i)}$ is an unsplittable flow for \sinks in $R_1$; 
\item $y^{(i+1)}$ is a $2$-splittable flow for the \sink-set $R_2$; and
\item $\bigl|(y^{(i+1)}_a+\tf^{(i)}_a)-y^{(i)}_a\bigr|\leq 3.5\thresh\leq\frac{7d_{\max}}{3}$
for all $a\in A$.
\end{flenumerate}
\end{lemma}

We prove the above lemma shortly, but 
first we wrap up the proof of $\pm O(\log k)\cdot d_{\max}$ edge-congestion error assuming
this.  

\begin{theorem} \label{logkthm}
The unsplittable flow $\tf$ returned satisfies $|\tf_a-\by_a|\leq O(\log k)\cdot d_{\max}$
for all $a\in A$.
\end{theorem}

\begin{proof}
Note that in the final iteration $i^*$, we must have $|\ts|=1$, and so $y^{(i^*+1)}=\vec{0}$.
So $\tf-\by=\sum_{i=1}^{i^*}\bigl(\tf^{(i)}+y^{(i+1)}-y^{(i)}\bigr)$, and hence, by
Lemma~\ref{iterinv} (c), it follows that 
$|\tf_a-\by_a|\leq i^*\cdot\frac{7d_{\max}}{3}$ for all $a\in A$.
Since $k=|T|$ is a power of $2$, it follows that $|\ts|$ halves in each iteration.
So $i^*=1+\log_2 k$. 
This proves the theorem.
\end{proof}

\begin{theorem}[Corollary of Theorem~\ref{logkthm}] \label{costlogk}
Given a splittable flow $\by$ for a min-cost \ssufp instance, 
one can obtain in polynomial time an unsplittable flow $\tf$ of no greater cost 
satisfying $|\tf_a-\by_a|\leq O(\log k)\cdot d_{\max}$ for every arc $a$. 
This holds for arbitrary arc costs, i.e., even if some arcs have negative cost.
\end{theorem}

\begin{proof}
This follows from Theorem~\ref{costredn}: property (*) is the property that the flow is
unsplittable, and Algorithm~\ref{logkalg} supplies the algorithm $\alg$ for unweighted
\ssufp. 
\end{proof}

\begin{proofof}{Lemma~\ref{iterinv}}
If $|\ts|=1$, then the lemma follows trivially, so assume otherwise.
Recall that $\tf^{(i)}$ and $y^{(i+1)}$ are defined in step~\ref{newflowdef}.
Part (a) follows by construction. Part (b) also essentially follows by definition:
$\sum_{v\in R_2}\exc_v\cdot\bigl(\chi^{\Pf_{\sg(v)}}+\chi^{\Ppr_{v}}\bigr)$ sends
$\exc_v$ flow from $s$ to each \sink $v\in R_2$, and $h$ sends $\thresh$ flow unsplittably
from $s$ to each \sink $v\in R_2$. 
So $y^{(i+1)}$, which is the sum of these two vectors, routes $d_v$
flow from $s$ to every \sink in $R_2$ along at most two paths.

For part (c), we keep track of the edge-congestion errors due to the flow computations in
steps~\ref{zdefstep}, \ref{fdefstep}, \ref{hpdefstep}. 
The vector $y^{(i+1)} +\tf^{(i)}-y^{(i)}$ expands out to
\begin{alignat*}{1}
\ & h-y^{(i)} 
+\sum_{(u,v;r)\in\tset}(\thresh+\exc_u+\exc_v)\cdot\chi^{\Pf_r}
+\sum_{u\in R_1}d_u\cdot\chi^{\Ppr_{u}}+\sum_{v\in R_2}\exc_v\cdot\chi^{\Ppr_{v}}
\\
=\ & h-y^{(i)} 
+g^{(1)}+\sum_{u\in R_1}d_u\cdot\chi^{\Ppr_{u}}+\sum_{v\in R_2}\exc_v\cdot\chi^{\Ppr_{v}} 
\tag{\small by definition of $g^{(1)}$ in step~\ref{fdecomp}}
\\
=\ &
(h-y'')-y^{(i)} 
+g^{(1)}+g^{(2)}+y'+\sum_{u\in\ts}(0.5\thresh-\exc_u)\cdot\chi^{\Ppr_{u}}
+\sum_{u\in R_1}d_u\cdot\chi^{\Ppr_{u}}+\sum_{v\in R_2}\exc_v\cdot\chi^{\Ppr_{v}}
\tag{\small by definition of $y''$ in step~\ref{hdefstart}}
\\
=\ & (h-y'')-y^{(i)} 
+(f-z')+y'+z'
+\sum_{u\in R_1}1.5\thresh\cdot\chi^{\Ppr_{u}}+\sum_{v\in R_2}0.5\thresh\cdot\chi^{\Ppr_{v}}
\tag{\small since $f=g^{(1)}+g^{(2)}$}
\\
=\ & (h-y'')+(f-z')+\Bigl(z-\bigl(y^{(i)}-y'\bigr)\Bigr)
+\sum_{u\in R_1}0.5\thresh\cdot\chi^{\Ppr_{u}}-\sum_{v\in R_2}0.5\thresh\cdot\chi^{\Ppr_{v}}.
\tag{\small by definition of $z'$ in step~\ref{zpdefstep}}
\end{alignat*}
We have $|z_a-(y^{(i)}_a-y'_a)|\leq\thresh$ and $|h_a-y''_a|\leq\thresh$ for all $a\in A$ by
definition (see steps~\ref{zdefstep}, \ref{hpdefstep}). We also have
$|f_a-z'_a|\leq\thresh$ for all $a\in A$, since $f$ is $2\thresh$-integral and $z'$ is
$\thresh$-integral. Hence, $\bigl|y^{(i+1)}_a+\tf^{(i)}_a-y^{(i)}_a\bigr|\leq 3.5\thresh$
for all $a\in A$.
\end{proofof}

\begin{theorem} \label{altapx}
Consider a min-cost \ssufp instance 
$\bigl(D=(V,A),\{c_a\}_{a\in A},s\in V,T\sse V,\{d_t\}_{t\in T}\bigr)$ with 
$d_t\geq\thresh$ for all $t\in T$, and a splittable flow $\by$. 
Consider running the following modified version of Algorithm~\ref{logkalg} on this input:
\begin{flitemize}[itemsep=0.1ex]
\item run the while loop in step~\ref{loopstart} for only one iteration; 
\item in step~\ref{basestep}, choose a shortest $s\leadsto t$ path to route the demand of
\sink $t$;
\item obtain flows $\bz$, $f$, and $h'$ in steps~\ref{zdefstep}, \ref{fdefstep}, and
\ref{hpdefstep} respectively by computing a min-cost flow (as opposed to some feasible
flow), where in step~\ref{hpdefstep}, we set $c_{u,t_{uv}}=c_{v,t_{uv}}=0$ for all
$(u,v;r)\in\tset$.
\end{flitemize}  
%
Then, $\hy=\tf^{(1)}+y^{(2)}$ is $2$-splittable flow $\hy$ satisfying
$c^T\hy\leq 1.5c^T\by$ and
$d_{\max}\cdot c\bigl(\supp(\hy)\bigr)\leq 2.25\cdot c^T\by$, and 
$|\hy_a-\by_a|\leq \frac{7d_{\max}}{3}$ for all $a\in A$.  
So running the \dgg algorithm on $\hy$ yields an unsplittable flow $\tf$ of cost at
most $3.75\cdot c^T\by$ such that $\tf_a\leq\by_a+\frac{10d_{\max}}{3}$ for all $a\in A$.
\end{theorem}

\begin{proof}
If $|\ts|=1$ with $\ts=\{t\}$, then $\hy=\tf^{(1)}=\tf$ and the lemma follows immediately
since we route $d_t$ along a shortest $s\leadsto t$ path. So suppose otherwise.
Let $C=c^T\by$. 
The guarantees for $\tf$ follow from the guarantees for $\hy$, and they 
in turn follow from Lemma~\ref{iterinv} (c) and its proof. 
Taking $i=1$ in Lemma~\ref{iterinv} (c), we obtain that
$|\hy_a-\by_a|\leq\frac{7d_{\max}}{3}$ for all $a\in A$.
In the proof of Lemma~\ref{iterinv}, we show that
\begin{equation}
y^{(i+1)}+\tf^{(i)}-y^{(i)}=(h-y'')+(f-z')+\Bigl(z-\bigl(y^{(i)}-y'\bigr)\Bigr)
+\sum_{u\in R_1}\tfrac{\thresh}{2}\cdot\chi^{\Ppr_{u}}-\sum_{v\in R_2}\tfrac{\thresh}{2}\cdot\chi^{\Ppr_{v}}.
\label{altapxineq}
\end{equation}
Taking $i=1$ (i.e., the first iteration), 
since $c^T(h-y'')$, $c^T(f-z')$ and $c^T\bigl(z-(\by-y')\bigr)$ are all
nonpositive, we obtain that 
$c^T\hy-c^T\by\leq 0.5\thresh\cdot c\bigl(\supp(z)\bigr)\leq 0.5c^Tz$, where the last
inequality is because $z$ is a $\thresh$-integral flow. Also, 
$c^Tz\leq c^T(\by-y')\leq C$. So $c^T\hy\leq 1.5C$.

The support of $\hy$ is contained in
$\bigl(\bigcup_{u\in\ts}\Ppr_u\bigr)\cup\supp\bigl(g^{(1)}\bigr)\cup\supp(h)$ 
Since $g^{(1)}_a\geq\thresh$ for all $a\in\supp\bigl(g^{(1)}\bigr)$ and $h$ is a
$\thresh$-integral flow, we have 
$\thresh\cdot c\bigl(\supp(\hy)\bigr)\leq\sum_{u\in\ts}\thresh\cdot c(\Ppr_u)+c^Tg^{(1)}+c^Th$. 
Also, $c^Th\leq c^Ty''$. Plugging in $y''$ and simplifying, we have
\begin{alignat*}{1}
\sum_{u\in\ts}\thresh\cdot c(\Ppr_u)+c^Tg^{(1)}+c^Th
& \leq \sum_{u\in\ts}1.5\thresh\cdot c(\Ppr_u)+c^Ty'+c^Tf \\
& \leq \sum_{u\in\ts}1.5\thresh\cdot c(\Ppr_u)+c^Ty'+c^Tz' \\ 
& \leq c^Ty'+1.5c^Tz 
\leq 1.5c^T\by. 
\end{alignat*}
So $d_{\max}\cdot c\bigl(\supp(\hy)\bigr)\leq 2.25C$.
%
\end{proof}

\section{Tradeoff results} \label{tradeoffsec}
We now present some results that trade off either the
cost approximation or the ``unsplittability of the flow'' with the edge-congestion
error. 
First, generalizing Theorem~\ref{maindir}, we show that one can tradeoff the cost
approximation and the additive edge-congestion error (Theorem~\ref{tradeoff}). 
Second, 
we consider a relaxation of unsplittable flows that refines $2$-splittable flows, and show
that one can tradeoff two-sided edge-congestion error using this relaxation
(Theorem~\ref{numpaths}). 
Finally, we show that by combining these two approaches, one can obtain an unsplittable
flow that achieves $(1+\ve)$-factor cost-approximation and
$O\bigl(\log\frac{1}{\ve}\bigr)d_{\max}$ edge-congestion error, for any $\ve>0$
(Theorem~\ref{costfptas}). 

\begin{theorem} \label{tradeoff}
For any $0<\ve\leq 1$, one can obtain a (polytime) 
$\bigl(2+\ve,1+\frac{3}{\ve}\bigr)$-approximation algorithm for min-cost \ssufp. 
\end{theorem}

\begin{proof}
We first consider min-cost \ssufp instances where all demands are at least
$\frac{d_{\max}}{1+\ve}$ and argue that one can obtain a
$\bigl(2+\ve,\frac{3+\ve}{1+\ve}\bigr)$-approximation algorithm for these instances. 
Theorem~\ref{rednthm} then shows that this yields a
$\bigl(2+\ve,1+\frac{3}{\ve}\bigr)$-approximation algorithm for all instances.  

So consider a min-cost \ssufp instance 
$\bigl(D=(V,A),\{c_a\}_{a\in A},s,T,\{d_t\}_{t\in T}\bigr)$ with 
$d_t\geq\thresh=\frac{d_{\max}}{1+\ve}$ for all $t\in T$, and a splittable flow $\by$.
We obtain the stated tradeoff by
choosing $\thresh$ as the threshold (instead of $0.5d_{\max}$) in steps~\ref{fdef}
and~\ref{hdef} of Algorithm~\ref{diralg}, and choosing arc costs in step~\ref{hdef} that
capture $d_{\max}\cdot c\bigl(\supp(h)-\supp(f)\bigr)$.
This yields a better bound on
$c^T\hy+d_{\max}\cdot c\bigl(\supp(\hy)\bigr)$, and hence the cost of the unsplittable
flow, but also translates to a larger edge-congestion error when we move from
larger-than-$\thresh$-demand instances to arbitrary instances. 
 
To elaborate, we now define $\exc_t=d_t-\thresh$ for all $t\in T$, and take $y'\leq\by$
to be a flow routing $\exc_t$ units from $s$ to every $t\in T$.
We compute a min-cost $\thresh$-integral flow $f$ routing $\thresh$ units to each \sink,
respecting the lower bounds and capacities $\floor[{\thresh}]{\by_a-y'_a}$,
$\ceil[{\thresh}]{\by_a-y'_a}$ for all $a\in A$. 
Letting $\{\Pf_t\}_{t\in T}$ be a path-decomposition of
$f$, we take $g^{(1)}$ and $g^{(2)}$ to be respectively the flows that route
$\thresh-\exc_t$ units, and $\exc_t$ units along $\Pf_t$ respectively, to each $t\in T$. 
Define $\tc_a=c_a$ if $a\in\supp(f)$ and $c_a\bigl(1+\frac{d_{\max}}{\thresh}\bigr)$
otherwise. 
We compute a minimum $\tc$-cost $\thresh$-integral flow $h$ routing $\thresh$ units from
$s$ to each \sink, respecting the lower bounds and capacities
$\floor[{\thresh}]{y'_a+g^{(1)}_a}$, $\ceil[{\thresh}]{y'_a+g^{(1)}_a}$. We then run the \dgg
algorithm on the $2$-splittable flow $\hy=h+g^{(2)}$ to obtain the unsplittable flow $\tf$
(exactly as in Algorithm~\ref{diralg}).

The analysis is essentially the same as that in Section~\ref{dir}. 
We have 
$\hy-\by=\bigl(h-(y'+g^{(1)})\bigr)+\bigl(f-(\by-y')\bigr)$, 
so $|\hy_a-\by_a|\leq\frac{2d_{\max}}{1+\ve}$, and hence
$\tf_a\leq\by_a+\frac{3+\ve}{1+\ve}\cdot d_{\max}$ for all $a\in A$. 
We also have 
\begin{equation*}
\begin{split}
c^T\tf & \leq c^Th+c^Tg^{(2)}+d_{\max}\cdot c\bigl(\supp(h)-\supp(f)\bigr)
+d_{\max}\cdot c\bigl(\supp(f)\bigr) \\
& \leq \tc^Th+c^Tg^{(2)}+\tfrac{d_{\max}}{\thresh}\cdot c^Tf \\
& \leq \tc^T\bigl(y'+g^{(1)}\bigr)+c^Tg^{(2)}+\tfrac{d_{\max}}{\thresh}\cdot c^Tf \\
& \leq\Bigl(1+\tfrac{d_{\max}}{\thresh}\Bigr)c^Ty'+\Bigl(1+\tfrac{d_{\max}}{\thresh}\Bigr)c^Tf
\leq\Bigl(1+\tfrac{d_{\max}}{\thresh}\Bigr)c^T\by = (2+\ve)\cdot c^T\by. \qedhere
\end{split}
\end{equation*}
\end{proof}

To describe the second tradeoff result, we first define the relaxation of unsplittable
flows that we consider. 
Recall that in a $2$-splittable flow, we have a path-decomposition where the demand of
every \sink is routed on at most $2$ paths. All our results first obtain a $2$-splittable
flow, and then convert this to an unsplittable flow. A $2$-splittable flow could
potentially as many as $2k$ source-\sink paths to route all $k$ \sinks, and one way of
refining this and moving closer to unsplittable flows is to further restrict the
{\em total} number of paths used in the path-decomposition.
Say that a (splittable) flow is a {\em $(p,q)$-splittable flow}, where $p,q\geq 1$, 
if it admits a (explicitly specified) path-decomposition where: (a) every \sink
is routed on at most $p$ paths; and (b) the total number of paths used is at most 
$q|T|$. Thus, a $(1,1)$-splittable flow is precisely an unsplittable flow, and so is a
$(\bullet,1+\ve)$-splittable flow, where $\ve<\frac{1}{|T|}$; also, every
$2$-splittable flow is a $(2,2)$-splittable flow. 
Algorithm~\ref{logkalg} returns a $(2,2)$-splittable flow with 
$\pm O(\log k)\cdot d_{\max}$ edge-congestion error.
We show that by modifying its termination condition, we
can obtain the following interesting tradeoff result.

\begin{theorem} \label{numpaths}
Let $\ve>0$.
Consider running Algorithm~\ref{logkalg} on an \ssufp instance
$\bigl(D=(V,A),s,T,\{d_t\}_{t\in  T}\bigr)$ and flow $\by\in\R_+^A$,
but stopping at the first iteration $\hti$ for which  
we have $|\ts|\leq\ve k$ after the update in step~\ref{update}, 
i.e., at most $\ve k$ \sinks are left.
Then, $\hy=\tf^{(1)}+\tf^{(2)}+\ldots+\tf^{(\hti)}+y^{(\hti+1)}$ is 
a $(2,1+\ve)$-splittable flow and 
$|\hy_a-\by_a|\leq O\bigl(\log\frac{1}{\ve}\bigr)\cdot d_{\max}$ for all $a\in A$.
\end{theorem}

\begin{proof}
The guarantee follows from Lemma~\ref{iterinv}. Parts (a) and (b) of Lemma~\ref{iterinv}
show that $\hy$ is a $2$-splittable flow using at most $k-|\ts|+2\cdot|\ts|\leq(1+\ve)k$
paths, i.e., $\hy$ is a $(2,1+\ve)$-splittable flow.
Summing up the inequality given by Lemma~\ref{iterinv} (c) for $i=1,\ldots,\hti$, we
obtain that $|\hy_a-\by_a|\leq \hti\cdot\frac{7d_{\max}}{3}$.
Finally, $\hti$ is at most the maximum length of a sequence of the form
$k_1=k,\ldots,k_{i+1}={k_i/2},\ldots,k'$, where $k'\leq\ve k$, and
all other terms in the sequence are larger than $\ve k$. (Recall that $k$ is a power of $2$.)
If we 
decrease $k'$, then the length of the sequence does not decrease,
so we can upper bound the maximum length by taking 
$k'$ to be the largest power of $2$ that is at most
$\ve k$. This yields the bound 
$i^*\leq 1+\log_2 k-\floor{\log_2 (\ve k)}=O\bigl(\log\frac{1}{\ve}\bigr)$. 
This proves the theorem.
\end{proof}

\begin{corollary} \label{costnumpaths}
Given a splittable flow $\by$ for a min-cost \ssufp instance, for any $\ve>0$, one can
obtain in polynomial time a $(2,1+\ve)$-splittable flow $\hy$ of no greater cost
satisfying $|\hy_a-\by_a|\leq O\bigl(\log\frac{1}{\ve}\bigr)\cdot d_{\max}$ for every arc
$a$. This holds for arbitrary arc costs, i.e., even if some arcs have negative cost.
\end{corollary} 

\begin{proof}
As with Theorem~\ref{costlogk}, this follows from Theorem~\ref{costredn}: property (*) is
the property that the flow is $(2,1+\ve)$-splittable, and Theorem~\ref{numpaths} supplies
the algorithm $\alg$ for unweighted \ssufp.  
\end{proof}

Finally, we show that by combining Theorem~\ref{tradeoff} and the iterative approach in
Algorithm~\ref{logkalg}, one can reduce the cost-approximation factor in 
Theorem~\ref{tradeoff} to $(1+\ve)$ at the expense of a larger edge-congestion error. 

\begin{theorem} \label{costfptas}
For any $\ve>0$, one can obtain a (polytime)
$\bigl(1+\ve,\,O(\log\frac{1}{\ve})\bigr)$-approximation algorithm for min-cost \ssufp.
\end{theorem}

\begin{proof}
Let $\bigl(D=(V,A),\{c_a\},s,T,\{d_t\}\bigr)$ be an instance of min-cost \ssufp and
$\by\in\R_+^A$ be a given splittable flow.
Two main ideas go into obtaining the stated result. Since we are considering min-cost
\ssufp, we modify Algorithm~\ref{logkalg} as in Theorem~\ref{altapx}. In an iteration $i$
of Algorithm~\ref{logkalg}:  
\begin{flenumerate}[label=(\arabic*), itemsep=0.1ex]
\item in step~\ref{basestep}, we route flow along a shortest $s\leadsto t$ path.
\item in step~\ref{ypdefstep}, we obtain $y'$ such that $c^Ty'\leq c^Ty^{(i)}/3$;
  Claim~\ref{ypbnd} shows that this is always possible.
\item in steps~\ref{zdefstep} and~\ref{fdefstep}, we take $\bz$ and $f$ to be
minimum-cost flows; 
\item in step~\ref{hpdefstep}, we also compute a minimum-cost flow but with  
suitably-chosen arc costs (for the digraph $D'$) as we elaborate upon below.
\label{arccosts}
\end{flenumerate}
Note that Lemma~\ref{iterinv} continues to hold for this modification of
Algorithm~\ref{logkalg}, since costs do not play a role in Algorithm~\ref{logkalg}.  
The key insight is that we can choose arc costs for $D'$ 
so that in addition to 
the properties in Lemma~\ref{iterinv}, the flows $\tf^{(i)}$, 
$y^{(i+1)}$, and $y^{(i)}$ satisfy the following cost inequality, for a given parameter
$\ld\geq 1$:
\begin{equation}
c^T\tf^{(i)}+\ld\cdot c^Ty^{(i+1)}\leq\Bigl(1+\tfrac{2}{3}\cdot(\ld-1)\Bigr)\cdot c^Ty^{(i)}.
\label{costinver}
\end{equation}
%
If $\ld>1$ then $\ld>1+\frac{2}{3}\cdot(\ld-1)$, so this shows that the cost of the
splittable flow 
drops by more than the cost of the unsplittable flow extracted in that iteration.
This cost-savings gets boosted in every iteration, and we can exploit this.
Consider the sequence $\ld_1:=(1+\ve)$,
$\ld_{i+1}=1+1.5(\ld_i-1)=1+1.5^i\ve$ (so $\ld_i=1+\frac{2}{3}(\ld_{i+1}-1)$)
for all $i\geq 0$. 
Let $\hti=1+\ceil{\ln_{1.5}\frac{1}{\ve}}=O\bigl(\log\frac{1}{\ve}\bigr)$.
Suppose $k\geq 2^{\hti-1}$, so that Algorithm~\ref{logkalg} runs for at least $\hti$ 
iterations. Then, taking $\ld=\ld_i$ in iteration $i$, and  
adding \eqref{costinver} for $i=1,\ldots,\hti$, (since $y^{(1)}=\by$) we
obtain that 
$c^T\bigl(\tf^{(1)}+\ldots+\tf^{(\hti)}\bigr)+2.5\cdot c^Ty^{(\hti+1)}\leq(1+\ve)c^T\by$. 
The second observation is that, given this inequality, we can finish up by using 
the $(2.5,7)$-approximation guarantee given by Theorem~\ref{tradeoff} to convert
$y^{(\hti+1)}$ to an unsplittable flow for the \sink-set $\ts$ remaining after $\hti$
iterations. This incurs cost at most 
$2.5\cdot c^Ty^{(\hti+1)}$ and edge-congestion error at most $7d_{\max}$. So
the combined unsplittable flow, for the entire \sink-set $T$, has cost at most
$(1+\ve)c^T\by$, and the total edge-congestion error is at most
$\bigl(O(\hti)+O(1)\bigr)d_{\max}=O\bigl(\log\frac{1}{\ve}\bigr)\cdot d_{\max}$ (where we
are also utilizing Lemma~\ref{iterinv} (c)).

If $k<2^{\hti}$, then we simply take $\ld_i=1$ in all iterations. In the final
iteration $i$, we have $y^{(i+1)}=\vec{0}$, so adding \eqref{costinver} across all
iterations, we obtain that the final unsplittable flow has cost at most $c^T\by$.

We now describe how to set arc costs in step~\ref{hpdefstep} of
Algorithm~\ref{logkalg} so as to obtain \eqref{costinver}, which will complete the proof
of the theorem. If $|\ts|=1$ in iteration $i$, then $y^{(i+1)}=\vec{0}$, and
\eqref{costinver} follows because $\tf^{(i)}$ routes flow on a shortest $s\leadsto t$ path
for the sole \sink $t\in\ts$. So suppose otherwise.

For each arc $a\in A$, we set 
$\tc_a=\ld\cdot c_a$; for every $(u,v;r)\in\tset$, and $w\in\{u,v\}$, we set
$\tc_{w,t_{uv}}=\frac{1}{\thresh}\cdot\exc_w(\ld-1)\cdot c(\Pf_{r})-c(\Ppr_w)$. 
As indicated above, we compute a minimum $\tc$-cost flow $h'$ in $D'$ (satisfying the 
node demands, lower bounds, and capacities in step~\ref{hpdefstep}); the rest of
the algorithm is unchanged.

Analyzing the cost and proving \eqref{costinver} is a bit tedious but straightforward.
We write $\tc^Th'=\ld c^Th+\ext_h$, where $\ext_h$ is the $\tc$-cost of $h'$ due to the
arcs in $A(D')-A$. Similarly, let $\tc^Ty''=\ld c^Ty''+\ext_{y''}$. 
Note that 
$\ext_h=\sum_{v\in R_2}\bigl[\exc_v(\ld-1)\cdot c(\Pf_{\sg(w)})-\thresh\cdot c(\Ppr_v)\bigr]$ 
and 
$\ext_{y''}=\sum_{u\in\ts}\bigl[\frac{\exc_u}{2}\cdot(\ld-1)\cdot c(\Pf_{\sg(u)})-\frac{\thresh}{2}\cdot c(\Ppr_u)\bigr]$.
Also, $\tc^Th'\leq\tc^Ty''$.

We upper bound $c^T\tf^{(i)}+\ld c^Ty^{(i+1)}-c^Ty^{(i)}$. 
Observe that \eqref{altapxineq} gives
\begin{equation}
c^T\bigl(\tf^{(i)}+y^{(i+1)}-y^{(i)}\bigr)\leq c^T(h-y'')
+\sum_{u\in R_1}\frac{\thresh}{2}\cdot 
c(\Ppr_u)-\sum_{v\in R_2}\frac{\thresh}{2}\cdot c(\Ppr_v). \label{ineq1}
\end{equation} 
\begin{alignat*}{1}
\text{So} \quad & c^T\tf^{(i)}+\ld c^Ty^{(i+1)}-c^Ty^{(i)} = 
c^T\Bigl(\tf^{(i)}+y^{(i+1)}-y^{(i)}\Bigr)+(\ld-1)c^Ty^{(i+1)} \\
\leq &\ c^Th-c^Ty''
+\sum_{u\in R_1}\tfrac{\thresh}{2}\cdot c(\Ppr_u)
-\sum_{v\in R_2}\tfrac{\thresh}{2}\cdot c(\Ppr_v)
+(\ld-1)c^Th+\sum_{v\in R_2}(\ld-1)\exc_v\cdot\bigl(c(\Pf_{\sg(v)})+c(\Ppr_v)\bigr)
\tag{\small using \eqref{ineq1}, plugging in $y^{(i+1)}$} \\
\leq &\ (\ld-1)c^Ty''+\ext_{y''}-\ext_h+\sum_{u\in\ts}\tfrac{\thresh}{2}\cdot c(\Ppr_u)
+\sum_{v\in R_2}\Bigl[(\ld-1)\exc_v\cdot c(\Pf_{\sg(v)})
+\bigl((\ld-1)\exc_v-\thresh\bigr)\cdot c(\Ppr_v)\Bigr]
\tag{\small using $\tc^Th'\leq\tc^Ty''$} \\
\leq &\ (\ld-1)c^Ty'+(\ld-1)c^Tg^{(2)}+\ext_{y''}
+\sum_{u\in\ts}\tfrac{\ld\thresh}{2}\cdot c(\Ppr_u)
-\sum_{u\in R_1}(\ld-1)\exc_u\cdot c(\Ppr_u)
\tag{\small plugging in $y''$ and $\ext_h$} \\
\leq &\ (\ld-1)c^Ty'
+(\ld-1)\cdot
\underbrace{\sum_{(u,v;r)\in\tset}\Bigl(\thresh-\tfrac{\exc_u+\exc_v}{2}\Bigr)\cdot
  c(\Pf_r)}_{\leq c^Tf/2} 
+\sum_{u\in\ts}(\ld-1)\cdot\tfrac{\thresh}{2}\cdot c(\Ppr_u) 
\tag{\small plugging in $g^{(2)}$ and $\ext_{y''}$, dropping
$\sum_{u\in R_1}(\ld-1)\exc_u\cdot c(\Ppr_u)$} \\
\leq &\ (\ld-1)c^Ty'+(\ld-1)\cdot\tfrac{c^Tf}{2}
+\sum_{u\in\ts}(\ld-1)\cdot\tfrac{\thresh}{2}\cdot c(\Ppr_u)
\leq (\ld-1)c^Ty'+(\ld-1)\tfrac{c^Tz}{2} \\
\leq &\ (\ld-1)\cdot\frac{c^Ty^{(i)}+c^Ty'}{2}\leq\tfrac{2(\ld-1)}{3}\cdot c^Ty^{(i)}.
\end{alignat*}
The last inequality follows since $c^Ty'\leq c^Ty^{(i)}/3$. 
\end{proof}

\begin{claim} \label{ypbnd}
In any iteration $i$, we can obtain a flow $y'$ routing $\exc_t$ flow to each \sink
$t\in\ts$ such that $c^Ty'\leq c^Ty^{(i)}/3$.
\end{claim}

\begin{proof}
As mentioned in Section~\ref{dir}, one way of obtaining $y'$ is by 
scaling the flow sent on paths in $\Pc_t$ in a path-decomposition of $y^{(i)}$ by
$\frac{\exc_t}{d_t}$, for every $t\in\ts$. We have $\frac{\exc_t}{d_t}\leq\frac{1}{3}$
since $\exc_t=d_t-\thresh$ and $\thresh=\frac{2d_{\max}}{3}$. So we have 
$y'_a\leq y^{(i)}_a/3$ for every arc $a$.
\end{proof}

\section{Undirected graphs} \label{undir} 
We now consider the setting of undirected graphs. Not surprisingly, our results for
directed graphs translate to this setting. But one needs to exercise some care in
formulating the problem on undirected graphs suitably, due to the fact that bidirecting
edges of the undirected graph---which is a common way of translating the problem
to a directed graph---creates cycles, while our results for digraphs assume that the 
underlying digraph is acyclic.
Complementing the resulting positive results, 
we show in Section~\ref{undirredn} that  
obtaining a cost-preserving unsplittable flow in undirected graphs is no easier than
obtaining cost-preserving unsplittable flows in directed graphs. More 
precisely, we present a reduction showing that if we have an algorithm for undirected
graphs that rounds a splittable flow to an unsplittable one without increasing its cost,
then one can obtain such an algorithm for directed graphs as well. 
Since Goemans' conjecture (for digraphs) is false, this implies that
it is not always possible obtain a cost-preserving unsplittable flow in an undirected graph
while increasing congestion by at most $d_{\max}$ on every edge.

\vspace*{-1ex}
\paragraph{Translating results obtained for digraphs.}
Consider an \ssufp instance 
$\bigl(G=(V,E),s\in V,T\sse V,\{d_t\}_{t\in T}\bigr)$ on an undirected
graph $G$, which we will also refer to as an undirected min-cost \ssufp instance. 
Let $\Pc_t$ now denote the collection of all $s$-$t$ paths in $G$, and
let $\Pc=\bigcup_{t\in T}\Pc_t$. 
Let $\gbi=(V,\ebi)$ be the digraph obtained from $G$ by bidirecting its edges; we call
$\gbi$ the bidirected version of $G$. 
A (splittable) flow in $G$, which we also sometimes refer to as an undirected flow, is a
tuple $(\bx_P)_{P\in\Pc}$ such that $\sum_{P\in\Pc_t}\bx_P=d_t$ for all $t\in T$. 
Overloading notation, this path-specification induces the edge-congestion vector 
$\bx\in\R_+^E$, where $\bx_e:=\sum_{P\in\Pc: e\in P}\bx_P$ is the total flow on edge $e$,
for all $e\in E$. 
Directing each path $P\in\Pc_t$ from $s$ to $t$ yields the path-specification of a
splittable flow in $\gbi$, which can be mapped to an arc-flow vector $\by\in\R_+^{\ebi}$
satisfying 
the usual flow conservation conditions that the net-inflow of a node $v$ is $-d(T)$ if
$v=s$, is $d_t$ if $v=t\in T$, and $0$ otherwise. Note that $\by$ also satisfies the
capacity constraints $\by_{u,v}\leq\bx_{uv},\, \by_{v,u}\leq\bx_{uv}$ (as also
$\by_{u,v}+\by_{v,u}\leq\bx_{uv}$) for all $uv\in E$.
We sometimes refer to a flow in $\gbi$ as a directed flow, and refer to $\by$ as the directed
flow corresponding to $\bx$.  
Say that an undirected flow $(\bx_P)_{P\in\Pc}$ is \{unsplittable, $2$-splittable,
$(2,1+\ve)$-splittable\} if the corresponding directed flow is \{unsplittable, $2$-splittable,
$(2,1+\ve)$-splittable\} respectively.


We say that an undirected flow $\bx$ is acyclic if the corresponding directed flow $\by$
is acyclic (recall that this means that there are no directed cycles in $\supp(\by)$). 
Note that acyclicity of $\bx$ is not directly a condition on $\supp(\bx)\sse E$ but a
condition on its corresponding directed flow; in particular, $\bx$ could be acyclic but
$\supp(\bx)$ could still contain cycles (in $G$). 
Note also that an acyclic directed flow $z\in\R_+^{\ebi}$ translates to an acyclic undirected
flow 
by simply taking the flow paths in a path-decomposition of $z$ and viewing them as
undirected paths; this undirected flow has edge-congestion vector 
$\bigl(\max\{z_{u,v},z_{v,u}\}\bigr)_{uv\in E}$.   

When considering undirected \ssufp $\bigl(G=(V,E),s,T,\{d_t\}\bigr)$, 
{\em we will assume that the input undirected flow $\bx$ is acyclic}.%
\footnote{That is, for the corresponding directed instance and the directed flow $\by$
corresponding to $\bx$, instead of assuming that the underlying digraph is 
acyclic, we assume that $\by$ is acyclic.} 
As with directed \ssufp this acyclicity assumption is needed when considering lower
bounds on the edge-congestion vector. If we are only interested in upper bounds on the
edge-congestion vector then acyclicity can be assumed without loss of generality since we
can always cancel flow along directed cycles in the support of the corresponding directed
flow. 
Under this acyclicity assumption, our results for directed \ssufp in
Sections~\ref{dir}--~\ref{tradeoffsec} translate easily to the undirected setting since we
can simply move to 
the acyclic digraph $\bigl(V,\supp(\by)\bigr)$, obtain a solution in this DAG and then
translate the resulting flow to a flow in $G$. 
For min-cost \ssufp, given edge costs $\{c_e\}_{e\in E}$, the cost of an undirected flow
$(\bx_P)_{P\in\Pc}$ is $\sum_{P\in\Pc}c(P)x_P$, which, in terms of
the associated edge-congestion vector $\bx\in\R_+^E$, is equal to $c^T\bx$. When moving to
directed min-cost \ssufp, we set the cost of both $(u,v)$ and $(v,u)$ to $c_{uv}$ for all
$uv\in E$. 
We obtain the following results for undirected \ssufp.

\begin{theorem} \label{undirthm}
Let $\bigl(G=(V,E),\{c_e\}_{e\in E},s,T,\{d_t\}_{t\in T}\bigr)$ be an undirected min-cost
\ssufp instance, and $(\bx_P)_{P\in\Pc}$ be an acyclic undirected flow with
edge-congestion vector also denoted $\bx\in\R_+^E$. In polynomial time, we can obtain:
\begin{flenumerate}[itemsep=0.1ex]
\item an unsplittable flow whose edge-congestion vector $\tf\in\R_+^E$ satisfies
$c^T\tf\leq (2+\ve)c^T\bx$ and $\tf_e\leq\bx_e+\bigl(1+\frac{3}{\ve}\bigr)d_{\max}$ for
all $e\in E$, for any $0<\ve\leq 1$ (follows from Theorem~\ref{tradeoff});

\item an unsplittable flow whose edge-congestion vector $\tf\in\R_+^E$ satisfies
$c^T\tf\leq (1+\ve)c^T\bx$ and $\tf_e\leq\bx_e+O\bigl(\log\frac{1}{\ve}\bigr)d_{\max}$ for
all $e\in E$, for any $\ve>01$ (follows from Theorem~\ref{costfptas});

\item a $2$-splittable flow whose edge-congestion vector $\hy\in\R_+^E$ satisfies
$c^T\hy\leq c^T\bx$ and $|\hy_e-\bx_e|\leq d_{\max}$ for all $e\in E$ (follows from
Theorem~\ref{hyrefinethm});

\item an unsplittable flow whose edge-congestion vector $\tf\in\R_+^E$ satisfies
$c^T\tf\leq c^T\bx$ and $|\tf_e-\bx_e|\leq O(\log k)\cdot d_{\max}$ for all $e\in E$
(follows from Theorem~\ref{logkthm});

\item a $(2,1+\ve)$-splittable flow whose edge-congestion vector $\hy\in\R_+^E$ satisfies
$c^T\hy\leq c^T\bx$ and $|\hy_e-\bx_e|\leq O\bigl(\log(\frac{1}{\ve}\bigr)\cdot d_{\max}$
for all $e\in E$ (follows from Theorem~\ref{numpaths} and generalizes part (d)). 
\end{flenumerate}
\end{theorem}

\subsection{A reduction from directed to undirected graphs for cost-preserving
  unsplittable flows} \label{undirredn}  
We now show that if we can obtain a cost-preserving unsplittable flow in undirected
graphs, then we can also obtain a cost-preserving unsplittable flow in directed graphs,
with the same edge-congestion error. 
%

Given a DAG $D=(V,A)$, let $G=(V,E)$ be the undirected graph obtained by ignoring the
directions of arcs in $D$, i.e., $E=\{uv: (u,v)\in A\text{ or }(v,u)\in A\}$; we call $G$ 
the undirected version of $D$. 

\begin{theorem} \label{undirrednthm}
Let $\bigl(D=(V,A),s,T,\{d_t\}\bigr)$ be a directed \ssufp instance. 
(Recall that $D$ is a DAG.) 
Let $G=(V,E)$ be the undirected version of $D$.  
Suppose we have an algorithm $\alg$ for the undirected \ssufp instance $(G,s,T,\{d_t\})$
that, given any nonnegative edge costs and any acyclic splittable flow $\bx$,
returns an unsplittable flow of cost at most that of $\bx$ that routes at most
$\bx_e+\beta\cdot d_{\max}$ flow on every edge $e$, where $\beta$ could be a function of
$(G,s,T,\{d_t\})$. 

Then, we can obtain an algorithm that given any nonnegative arc costs $\{c_a\}_{a\in A}$
and any splittable flow $\by$ in $D$, returns an unsplittable flow $\tf$ in $D$ such that   
$c^T\tf\leq c^T\by$ and $\tf_a\leq\by_a+\beta\cdot d_{\max}$ for all arcs $a\in A$.
This algorithm makes one call to $\alg$ and executes polynomially many operations.
\end{theorem}

\begin{corollary} \label{undirredncor}
If we have an algorithm for undirected min-cost \ssufp that given an input
splittable flow produces an unsplittable flow of no greater cost with edge-congestion
error at most $\beta\cdot d_{\max}$, then we also have such an algorithm for directed
min-cost \ssufp. Here $\beta$ may depend on the graph, the \sinks and their demands.
\end{corollary}

Lemma~\ref{topord} captures the key insight underlying the above reduction.
Let $D=(V,A)$ be a DAG, and $G=(V,E)$ be its undirected version.
%
Note that every edge $uv\in E$ has a unique orientation $(u,v)$ or $(v,u)$ in $D$
(since $D$ is acyclic); we call this arc in $D$ the directed arc corresponding to $uv$.
Given costs for arcs in $D$, we set the cost of every edge $uv\in E$ to be the cost of
the corresponding directed arc. For $Z\sse E$, we use
$\vec{Z}$ to denote the set of directed arcs corresponding to arcs in $Z$.
(Note that $D$ can be viewed as a specific orientation of the bidirected version of $G$.)  
Let $\pi:V\mapsto\R$ be node potentials such that $\pi_u-\pi_u\geq 1$ for every arc
$(u,v)\in A$. Such node potentials can be obtained, for instance, by considering a
topological ordering of $V$, and letting $\pi_u$ be the position of $u$ in this
ordering (where position $1$ refers to the first node in the ordering). Conversely, given
such node potentials, ordering nodes in increasing order of their $\pi_v$ values yields a
topological ordering of $V$. So 
we call such node potentials {\em ordering node potentials}.

\begin{lemma} \label{topord}
Define $\Dt_{u,v}=\pi_v-\pi_u$ for every arc $(u,v)\in A$, which defines corresponding
costs for edges in $G$ that we also denote by $\Dt\in\R^E$. 
(We have $\tc_e\geq 1$ for all $e\in E$.) 
Let $q,r\in V$ be nodes with $\pi_r>\pi_q$.
\begin{flenumerate}[topsep=0.4ex, itemsep=0ex]
\item If $P$ is a $q\leadsto r$ path in $D$, then $\Dt(P)=\pi_r-\pi_q$.
\item Let $Z\sse E$ be a $q$-$r$ path in $G$. 
If $\vec{Z}$ is a $q\leadsto r$ path in $D$, then $\Dt(Z)=\pi_r-\pi_q$; otherwise
$\Dt(Z)\geq\pi_r-\pi_q+2$. 
\end{flenumerate}
\end{lemma}

\begin{proof}
Part (a) is immediate because $\sum_{a\in P}\Dt_a$ yields a telescoping sum.
For part (b), if $\vec{Z}$ is a $q\leadsto r$ path in $D$, then by part (a), we have
$\Dt(Z)=\pi_r-\pi_q$.  
When $\vec{Z}$ does not correspond to a $q\leadsto r$ path in $D$,
we have to flip the orientation of some arcs $X\sse\vec{Z}$ in order to turn this into a
$q\leadsto r$ path $P$ in the bidirected version of $G$. 
Note that $X\neq\es$. 
Consider giving arc $(u,v)\in X$ after it has been flipped to $(v,u)$ 
(which is not an arc in $D$), 
the cost $\pi_u-\pi_v$ (note that $\pi_u<\pi_v$). 
Observe that each such flipping operation decreases the cost by at
least $2$, and the cost of $P$ 
is precisely $\pi_r-\pi_q$. 
%
Formally, 
$\Dt(X)=\sum_{(u,v)\in X}(\pi_v-\pi_u)\geq\sum_{(u,v)\in X}(\pi_u-\pi_v+2)$ since
$\pi_v-\pi_u\geq 1$ for all $(u,v)\in A$ and $X\sse A$. So 
\begin{equation*}
\begin{split}
\Dt(Z)=\Dt(\vec{Z})=\Dt(\vec{Z}-X)+\Dt(X)
& \geq\Dt(\vec{Z}-X)+\sum_{(u,v)\in X}(\pi_u-\pi_v)+2 \\
& =\sum_{(f,g)\in P}(\pi_g-\pi_f)+2=\pi_r-\pi_q+2. \qedhere
\end{split}
\end{equation*}
\end{proof}

The crux of Lemma~\ref{topord} is that a simple check on the cost of a path in $G$ can be
used to determine if it corresponds to a directed path in $D$. 
Clearly, by scaling the $\pi_v$'s we can amplify the gap between the costs of paths in $G$
that map to paths in $D$ and those that do not.
One can now lift this idea to unsplittable flows and argue that an unsplittable flow in
$G$ (given by its path-specification) maps to a directed unsplittable flow iff it
satisfies a certain cost bound.  

Let $\bigl(D=(V,A),\{c_a\}_{a\in A},s,T,\{d_t\}_{t\in T}\bigr)$ be a min-cost \ssufp
instance, and $\by\in\R_+^A$ be a splittable flow with cost $C=c^T\by$. 
Recall that we assume that $D$ is a DAG, and that $d_t\geq 1$ for all $t\in T$.
Let $G=(V,E)$ be the undirected version of $D$. Recall that $\Pc_t$ denotes the set of all
$s$-$t$ paths in $G$ and $\Pc=\bigcup_{t\in T}\Pc_t$.
We say that a flow $\bx=(\bx_P)_{P\in\Pc}$ in $G$ maps to a flow in $D$ if for every $P$
with $\bx_P>0$, we have that $\vec{P}$ is a path in $D$; note that in this case,
routing $\bx_P$ units of flow along the directed path $\vec{P}$ yields the
path-specification of a splittable flow in $D$.  
Let $\pi:V\mapsto\R$ be ordering node potentials for $D$. 
Since 
we care about the $c$-cost of the flow, we now perturb the $c_a$'s by adding a suitably
large multiple of the arc costs defined in Lemma~\ref{topord}. 

\begin{lemma} \label{unsplitmap}
Define arc costs $\tc_{u,v}:=c_{u,v}+(C+1)(\pi_v-\pi_u)$ for all $(u,v)\in A$, which
define corresponding costs for edges in $G$, also denoted $\tc$.
Consider the undirected min-cost \ssufp instance $(G,\tc.s,T,\{d_t\})$. 
We have 
\begin{flenumerate}[topsep=0.4ex, itemsep=0.1ex]
\item $\tc^T\by=C+(C+1)\sum_{y\in T}d_t(\pi_t-\pi_s)$; and
\item 
An unsplittable flow $(\tf^G_P)_{P\in\Pc}$ in $G$ maps to an unsplittable flow $\tf^D$ in
$D$ of $c$-cost at most $C$ 
iff 
$\sum_{P\in\Pc}\tc(P)\tf^G_P\leq C+(C+1)\cdot\sum_{t\in T}d_t(\pi_t-\pi_s)$.
\end{flenumerate}
\end{lemma}


\begin{proofof}{Theorem~\ref{undirrednthm}}
This follows essentially immediately from Lemma~\ref{unsplitmap}.
The algorithm for the directed min-cost \ssufp instance $(D,\{c_a\},s,T,\{d_t\})$ and
splittable flow $\by$ proceeds as follows. We obtain ordering node potentials
$\pi:V\mapsto\R_+$ and define arc costs $\tc\in\R_+^A$ as in Lemma~\ref{unsplitmap}, which
defines costs $\tc\in\R_+^E$ for the edges of $G$. Let $\bx$ be the splittable flow in $G$
obtained by taking a path-decomposition of $\by$ and ignoring the directions of edges on
the flow-carrying paths. As always, we denote the edge-congestion vector of this flow in
$\R_+^E$ also by $\bx$. Note that $\by_{u,v}=\bx_{uv}$ for all $(u,v)\in A$.  
We run \alg with edge costs $\tc\in\R_+^E$ and splittable flow $\bx$ to obtain an
unsplittable flow $\tf^G$ in $G$ of $\tc$-cost at most 
$\tc^T\bx=\tc^T\by$. Lemma~\ref{unsplitmap} then shows that $\tf^G$ maps to an unsplittable
flow $\tf^D$ in $D$ of cost at most $c^T\by$. 
Also, $\tf^D_{u,v}=\tf^G_{uv}\leq\bx_{uv}+\beta\cdot d_{\max}=\by_{u,v}+\beta\cdot
d_{\max}$ for all $(u,v)in A$.  
\end{proofof}

\begin{proofof}{Lemma~\ref{unsplitmap}}
Let $\Dt_{u,v}=\pi_v-\pi_u$ for all $(u,v)\in A$, as in Lemma~\ref{topord}. 
Let $\D_t$ denote the set of $s\leadsto t$ paths in $D$ and $\D=\bigcup_{t\in T}\D_t$.
Let $(\by_Q)_{Q\in\D}$ be a path-decomposition of $\by$. By Lemma~\ref{topord}, we have
$\Dt(Q)=\pi_t-\pi_s$ for all $Q\in\D_t$. Part (a) follows because 
\begin{equation*}
\tc^T\by=\sum_{Q\in\D}\tc(Q)\by_Q
=\sum_{Q\in\D}c(Q)\by_Q+(C+1)\cdot\sum_{t\in T}\sum_{Q\in\D_t}\Dt(Q)\cdot\by_Q
=C+(C+1)\sum_{t\in T}(\pi_t-\pi_s)d_t.
\end{equation*}

For part (b), let $\tf^G$ route the flow of \sink $t\in T$ along the path $\Ptf_t\in\Pc_t$
for all $t\in T$. 
We have 
\begin{equation}
\sum_{P\in\Pc}\tc(P)\tf^G_P
=\sum_{t\in T}\Bigl[c(\vPtf_t)+(C+1)\Dt(\vPtf_t)\Bigr]d_t
=\sum_{P\in\Pc}c(P)\tf^G_P+(C+1)\cdot\sum_{t\in T}\Dt(\vPtf_t)d_t.
\label{cineq}
\end{equation}
If $\tf^G$ maps to a flow $\tf^D$ in $D$ then by definition, $\vPtf_t$ is an
$s\leadsto t$ path in $D$ and $\tf^D$ routes $d_t$ flow along
$\vPtf_t$, for all $t\in T$.
Note then that the $c$-costs of $\tf^G$ and $\tf^D$ are the same.
By Lemma~\ref{topord}, $\Dt(\vPtf_t)=\pi_t-\pi_s$ for all $t\in T$.
So if $\sum_{P\in\Pc}c(P)\tf^G_P=\sum_{Q\in\D}c(Q)\tf^D_Q\leq C$ then
by \eqref{cineq}, we obtain that 
the $\tc$-cost of $\tf^G$ is at most $C+(C+1)\cdot\sum_{t\in T}d_t(\pi_t-\pi_s)$.

Conversely, suppose the $\tc$-cost of $\tf^G$ is at most 
$C+(C+1)\cdot\sum_{t\in T}d_t(\pi_t-\pi_s)$. We first argue that this implies that
$\vPtf_t$ is an $s\leadsto t$ path in $D$ for all $t\in T$, showing that $\tf^G$ maps
to an unsplittable flow in $D$. Suppose this does not
hold for some \sink $t^*\in T$. Then, by Lemma~\ref{topord}, we have
$\Dt(\vec{\Ptf_{t^*}})\geq\pi_{t^*}-\pi_s+2$. We also have
$\Dt(\vPtf_t)\geq\pi_t-\pi_s$ for all $t\in T$, by Lemma~\ref{topord}.
So by \eqref{cineq}, the $\tc$-cost of $\tf^G$ is at least
\begin{equation*}
(C+1)d_{t^*}\bigl(\pi_{t^*}-\pi_s+2)+\sum_{t\in T:t\neq t^*}d_t(\pi_t-\pi_s)
\geq 2(C+1)+(C+1)\cdot\sum_{t\in T}\Dt(\vPtf_t)d_t
\end{equation*}
which yields a contradiction.
So for all $t\in T$, we have that $\vPtf_t$ is an $s\leadsto t$ path in $D$ and hence
$\Dt(\vPtf_t)=\pi_t-\pi_s$. So \eqref{cineq} coupled with the bound on the $\tc$-cost
of $\tf^G$ shows that $\sum_{P\in\Pc}c(P)\tf^G_P\leq C$.
As before, since $\tf^G$ maps to a flow $\tf^D$ in $D$, the $c$-costs of $\tf^G$ and
$\tf^D$ the same. This completes the proof of part (b).
\end{proofof}

\begin{remark}
The reduction in Theorem~\ref{undirrednthm} is in fact quite general and
shows that for directed min-cost \ssufp, if we seek to convert a splittable flow into a
a cost-preserving unsplittable flow that also satisfies some other property, then we can
obtain this given such an algorithm for undirected min-cost \ssufp.
More precisely, let $\F^D$ be some collection of unsplittable flows in $D$. Let $\F^G$ be
the collection of unsplittable flows in $G$ obtained by taking each flow in
$\F^G$ and mapping it to a flow in $G$ by ignoring arc directions when considering a
path-decomposition of the flow. By definition, each flow in $\F^G$ maps to a flow in $D$ 
that lies in $\F^D$.
Suppose we have an algorithm $\alg$ that, given any edge costs and any
acyclic splittable flow $\bx$ in $G$, returns an unsplittable flow in $\F^G$ of cost at
most the cost of $\bx$. Then we can obtain an algorithm that given arc costs $c\in\R_+^A$
and any splittable flow $\by\in\R_+^A$ returns an unsplittable flow in $\F^D$ of cost at
most $c^T\by$.
\end{remark}

\section*{AI disclosure}
Some of the results presented here have evolved to their present form through 
interaction with AI tools, specifically, GPT-6.2 Astra and GPT-6.1 Sol.
The writing was done entirely by the authors, who take full responsibility for the
contents of the paper. 
We discuss the GPT-interaction in some detail below, in the interest of transparency
and in case this may be helpful to other researchers.

The authors could initially obtain $\pm O(\log k)\cdot d_{\max}$ edge-congestion error for
undirected \ssufp using the pairing-\sinks idea in Algorithm~\ref{logkalg}.  
This does not however imply the cost-preservation bound in Theorem~\ref{undirthm} (d) from
the reduction in~\cite{SwamyTVZ26}.%
\footnote{This is because the unsplittable flow, viewed as a directed flow, may use an edge
in the opposite direction as the splittable flow, so one does not satisfy the property
that the directed version of the unsplittable flow uses only arcs in the support of the
directed version of the splittable flow.}
In the course of this discussion, GPT came up with the reduction presented in
Section~\ref{undirredn} showing that obtaining a cost-preserving unsplittable flow in
undirected graphs is as hard as obtaining such a flow in directed graphs.
This motivated the authors to consider approximate cost preservation. Following up on
an idea of the authors, GPT suggested the idea of bounding the cost of small-flow arcs (as
defined in Section~\ref{dir}) by rerouting flow along a shortest-path tree; this can be
used to obtain an $\bigl(O(1),O(1)\bigr)$-approximation for undirected min-cost \ssufp.
The authors were able to distill the main ideas from this result and extend them to obtain 
the results in Sections~\ref{dir}--\ref{tradeoffsec} for min-cost \ssufp on directed graphs.
Finally, GPT suggested the tradeoff result in Theorem~\ref{costfptas} showing that one can
obtain cost approximation arbitrarily close to $1$.

\bibliographystyle{abbrv}
\bibliography{literature}

\appendix

\section{\npcomplete{}ness of finding a path-decomposition of an unsplittable flow}
\label{append-hardness}
We show that determining if an edge-congestion vector in an acyclic digraph can be
expressed as the path-decomposition of an unsplittable flow is \npcomplete.
Here is a simple reduction from \tpartition to this problem. Let
$a_1,\ldots,a_{3n}$ and $B$ be nonnegative integers with $\sum_{i=1}^{3n}a_i=nB$. The goal
in \tpartition is to determine if the $a_i$'s can be partitioned into $n$ triplets each
summing up to $B$. We may assume that $B/4<a_i<B/2$ for all $i\in[3n]$~\cite{GareyJ79} so 
that $a(S)=B$ for $S\sse[3n]$ implies that $|S|=3$. 

Consider the digraph with $n$ parallel $(s,t)$ arcs, and $3n$ \sinks located at $t$, with
the $i$-th \sink having demand $a_i$. Consider the edge-congestion vector where each
parallel arc carries flow $B$. Now determining if this corresponds to a path-decomposition
of an unsplittable flow is precisely the problem of whether one can (integrally) pack the
$a_i$'s within capacity $B$ on these $n$ parallel arcs, that is, a solution to
the \tpartition problem.

\end{document}